\documentclass[prb,aps,10pt,twocolumn]{revtex4-2}
\usepackage[T1]{fontenc}
\usepackage[utf8]{inputenc}
\usepackage{booktabs}
\usepackage[multiple]{footmisc}
\usepackage{lipsum}
\usepackage{rotating}
\usepackage{perpage}
\usepackage{chronology}
\usepackage{lipsum}
\usepackage{csquotes}

\usepackage{amssymb}
\usepackage{amsbsy}
\usepackage{amsmath}
\usepackage{abraces}
\usepackage{siunitx}
\usepackage{physics}
\usepackage[version=4]{mhchem}
\usepackage{bm}
\usepackage{bbm}
\usepackage{xfrac}
\usepackage{mathtools}
\usepackage{esint} % principal value integrals

\usepackage{tikz}
\usepackage{etoolbox}
\usepackage{graphics}
\usepackage{multirow}
\usepackage{url}
\usepackage{hyperref}
\usepackage{placeins}
\usepackage[normalem]{ulem}
\usepackage{subcaption}
\usepackage{enumitem}

\usepackage{ragged2e}
\makeatletter
\renewcommand{\@makecaption}[2]{%
  \vskip\abovecaptionskip
  \RaggedRight
  \sbox\@tempboxa{#1: #2}%
  \ifdim \wd\@tempboxa >\hsize
    #1: #2\par
  \else
    \box\@tempboxa\par
  \fi
  \vskip\belowcaptionskip
}
\makeatother

\usepackage{color}

\usepackage{cleveref}
\crefname{section}{Sec.}{Secs.}
\crefname{figure}{Fig.}{Figs.}
\crefname{table}{Tab.}{Tabs.}
\crefname{equation}{Eq.}{Eqs.}
\crefname{appendix}{App.}{Apps.}
\crefname{subappendix}{App.}{Apps.}
\def\refcite#1{Ref.~\cite{#1}} % cites

\newcommand{\mf}{\mathrm{mf}}           % mean field
\newcommand{\realpart}{\mathrm{Re}}     % real
\newcommand{\imagpart}{\mathrm{Im}}     % imaginary
\newcommand{\Qu}{\mathrm{Q}}            % quadratic
\newcommand{\Te}{\mathrm{T}}            % tetra
\newcommand{\mb}{\mathbf}

\def\op#1{\mb{#1}}

\newcommand{\oA}{\op{A}}

\newcommand{\oH}{\op{H}}

\newcommand{\oS}{\op{S}}

\newcommand{\Sz}{\oS^{z}}
\newcommand{\Sp}{\oS^{+}}
\newcommand{\Sm}{\oS^{-}}
\newcommand{\Sa}{\oS^{\alpha}}
\newcommand{\Sb}{\oS^{\beta}}

\newcommand{\vS}{\vec{\op{S}}}

\newcommand{\cVa}{V^{\alpha}}
\newcommand{\cVb}{V^{\beta}}

\newcommand{\cvV}{\vec{V}}

\def\dul#1{\underline{\underline{#1}}}

\def\expval#1{\langle#1\rangle}

\def\exp#1{\mathrm{e}^{#1}}

\newcommand{\JQ}{J_{\Qu}}

\newcommand{\JT}{J_{\Te}}

\newcommand{\im}{\texttt{i}}

\newcommand{\nB}{\vec{n}_{B}}

\newlength{\textarrow}
\usepackage{tikz} % circle around symbol

\usepackage{tikz} % circle around index

\newcommand{\opscalar}[2]{\left( #1 \middle| #2 \right)}

\newcommand{\Liouv}{\mathcal{L}}
\newcommand{\vcr}{\vec{r}}
\newcommand{\vck}{\vec{k}}
\newcommand{\conn}{\text{conn}}

\begin{document}

\title{Propagation of correlations in quantum magnets at infinite temperature}

\author{Timo Gräßer}
\email{timo.graesser@phys.chem.ethz.ch}
\author{Matthias Ernst}
\email{maer@ethz.ch}
\affiliation{Institute for Molecular Physical Sciences, ETH Zürich, 8093 Zürich, Switzerland}
\author{G\"otz S. Uhrig}%
\email{goetz.uhrig@tu-dortmund.de}
\affiliation{Condensed Matter Theory, Department of Physics, TU Dortmund University, 44227 Dortmund, Germany}
\date{\today}% It is always \today, today,

\begin{abstract}
    The study of large  magnetically disordered quantum magnets is of great importance in a variety of research areas, including the broad fields of magnetic resonance and quantum information science. A formidable yet crucial step towards understanding such systems is to capture how spin correlations propagate in space and time. These correlations enter many experimentally accessible quantities, such as the free-induction decay in nuclear magnetic resonance (NMR), the dynamical structure factor in scattering experiments, and spin diffusion and conductivity in transport studies. Here, we introduce a method to address the propagation of correlations. The approach extends the concept of local spin dynamic mean-field theory (spinDMFT) to a local self-energy using the Mori-Zwanzig formalism. This strategy allows us to access infinite-temperature spin dynamics very efficiently  over long times and large distances. We demonstrate this methodological advancement by computing the dynamical structure factor and determining diffusion constants in a Heisenberg paramagnet in two and three dimensions, benchmarked with data from dynamical high-temperature expansion. We apply the method to calculate NMR spectra and spin diffusion in CaF$_2$, showing its extendability to anisotropic systems with long-range interactions. Very good agreement with experimental data is achieved. The approach is highly efficient, parallelizable and flexible. Extensions to spatial disorder are envisaged with relevance to spin diffusion in dynamic nuclear polarization.
\end{abstract}

\maketitle

\section{Introduction}

The description of strongly-correlated quantum many-body systems is a notoriously difficult task. Yet, it is exactly these kinds of systems that exhibit the most exciting emergent phenomena, such as collective magnetism or superconductivity. While many of these phenomena are tied to phase transitions at low temperatures, quantum magnets host rich and non-trivial physics even in the hot, paramagnetic regime. Its microscopic understanding is important for a plethora of  applications, including magnetic sensing through nitrogen-vacancy centers \cite{schir14,rezai25}, the broad field of magnetic resonance \cite{Abragam61,Ernst90,Levitt01}, and the propagation of magnetic signals relevant in magnonics \cite{chuma15,flebu24}. 

The most complicated yet crucial step in understanding hot quantum magnets is to understand how spin correlations propagate in space and time. The spatiotemporal spin correlations directly enter many experimentally measurable quantities such as free-induction decays (FIDs) and other magnetic resonance signals \cite{Levitt01}, as well as the dynamical structure factor (DSF), which can be directly accessed by inelastic neutron scattering \cite{Forster75,loves87}. In the long-wavelength, long-time regime, the microscopic spin dynamics crosses over to spin diffusion for conserved or almost conserved quantities, generically magnetizations  \cite{bloem49,Forster75,ernst98}. This can be observed in the spin correlations as a transition from initial coherent oscillations to power law tails \cite{schuc20,joshi22}. Predicting the spin diffusion constant from the microscopic dynamics is far from trivial, since it requires accessing large distances and long times, which is particularly challenging in large interacting spin ensembles.

Despite decades of preceding research, spin diffusion remains a topic of active research in condensed matter physics. In contrast to older works, which mainly aimed at estimating diffusion constants directly \cite{benne65,lowe67,redfi68,kopie93,bonca95}, modern theoretical approaches are often able to target the entire momentum- and frequency-dependent DSF \cite{taras21,fitzn26}. The latter is related to the spatiotemporal spin correlations by Fourier transform and contains the diffusion constant in a special limit. Many recent works are tackling the question of where spin diffusion is normal and where it is anomalous or even absent, which strongly depends on the system dimensionality and the interaction range \cite{schuc20,joshi22}. The absence of spin diffusion might even be an indication of many-body localization in certain systems \cite{yao14,gopal15}. In the magnetic resonance community, interest in spin diffusion has experienced a considerable revival in the last two decades because it plays a key role in the efficiency of solid-state dynamic nuclear polarization (DNP) \cite{Wenckenbach16,eills23,stern21}. Efficient and flexible methods for accessing spatiotemporal spin dynamics are therefore in high demand.

%for accessing large spin ensembles 
Conventional approaches to spin dynamics include exact diagonalization or Chebyshev expansion technique \cite{weiss06}. Both are restricted to the description of a few tens of spins and therefore suffer from strong finite-size effects already in two dimensions and even more so in three dimensions. Prominent modern approaches are based on matrix product 
states (MPS), which are very powerful for one-dimensional systems and star-like topologies \cite{schol05,banul23,li26}. Generalizations to tensor networks can tackle two dimensional systems but become increasingly more complex and expensive as the connectivity of the system increases \cite{vlaar21,anand26} making them less suitable for three dimensional problems. Quantum Monte-Carlo (QMC) accesses equilibrium quantities in spin systems very efficiently \cite{sandv91}, even in two and three dimensions. However, it is limited to unfrustrated systems due to the sign problem \cite{helen00}, and obtaining real-time dynamics requires analytical continuation, which is generally ill-conditioned and particularly unreliable at high temperatures. The application to non-equilibrium systems subjected to pulses does not appear to be
possible. Further state-of-the art methods include cluster expansions such as the cluster-correlation expansion (CCE \cite{yang08}), which is frequently used to describe decoherence in central spin models, e.g., unpaired electron spins hosted by organic radicals \cite{canar20}.

Specifically for the high-temperature limit, the recently developed dynamic mean-field theory for spins (spinDMFT \cite{graes21}) represents a very efficient alternative to tackle highly connected interacting spin systems. Similar to other mean-field theories \cite{georg96}, spinDMFT becomes exact in the limit of infinite coordination numbers $z$ or dimensions $D$. Thus, it is complementary, performing well in the opposite limit compared to the above listed approaches that operate on a finite-size system. However, the usefulness of spinDMFT is notably limited by its locality. Spatial degrees of freedom can be accessed only by a cluster extension \cite{graes23,graes24}, which is more expensive
in numerical resources. Furthermore, it covers propagation only over a few ($\lessapprox 5$) lattice sites. 

% extending it to infinitely large systems.
In this article, we present a methodological development that extends spinDMFT to overcome the major disadvantage of locality. Among other things, the proposed method is able to access the spatiotemporal spin correlations over long times and large distances so that the DSF and spin transport can be addressed. The basis of the approach is to take the relevant part of the non-local spin dynamics from 
the analytic Mori-Zwanzig formalism \cite{nakaj58,zwanz60,mori65,Forster75}. We express the spin correlations in momentum and frequency domain by a continued fraction and terminate it by a local self-energy. 
The self-energy is determined by matching the spin autocorrelation to the one obtained from spinDMFT. The locality of the self-energy can be shown exactly in fermionic systems for $z\to\infty$ \cite{mulle89a}, which is the basis of the original DMFT \cite{georg96}. For spin systems, such a proof is more challenging due to the lack of an established diagrammatic perturbation theory
based on Wick's theorem. Yet, there are diagrammatic
approaches, see  Ref.\ \onlinecite{schne24}
and references therein. Power counting in the inverse 
dimension indicates that the self-energy becomes indeed
local for $D\to\infty$. 
In addition, we will support the locality of self-energies
on various levels of a continued fraction by numerical evidence. A striking aspect of the method is its efficiency. The computational bottleneck is the computation of the autocorrelation function, which, for small cluster sizes, requires only a few hours on a single computing core and is perfectly parallelizable.

The novel approach is tested for Heisenberg spins with $S=\frac12$ on a hypercubic lattice with nearest-neighbor interactions. Benchmark data are provided by the systematic and high-order dynamic high-temperature series expansion (Dyn-HTE) \cite{burka26a}. Dyn-HTE expands the Matsubara correlator in the inverse temperature $\beta$. The real-frequency dynamics is obtained by analytical continuation. We stress that this step is done analytically and is therefore exact \cite{burka26b}. Yet, only a finite number of frequency moments can be accessed in Matsubara space. This ultimately limits the accuracy of the approach, even at high temperatures. A particular strength of Dyn-HTE is that it also effectively accesses finite-temperature spin dynamics, which is currently not fully possible in spinDMFT, but first steps towards spinDMFT at finite temperature have been undertaken \cite{bieni26}. We compare the real-frequency DSF, the spin conductivity, and the diffusion constant obtained by our approach with those obtained by Dyn-HTE in the high-temperature limit.

We underline the flexibility of our approach by applying it to the high-field dynamics of nuclear spins in CaF$_2$, a typical model substance in NMR. This application demonstrates that the approach can also describe anisotropic spin systems with long-range interactions. The results are compared to published experimental data for the spin diffusion constant \cite{zhang98} and the free-induction decay \cite{engel74}.

We note that spin diffusion in regular crystals has already been extensively studied in the high-temperature regime. Our goal is to develop a flexible and efficient approach for spin transport phenomena, which is also applicable to more complicated systems. One aim is to access spatially disordered spin systems, which are important in the context of magnetic resonance and, particularly, DNP.  

The article is structured as follows. In \cref{subsec:departure}, we briefly summarize the basics of spinDMFT and point out its drawbacks regarding the access of spatial degrees of freedom. We also explain how the spin correlations can be expanded in a continued fraction and provide numerical evidence that the terms deeper in the fractions become increasingly local. This forms the basis for \cref{subsec:fullapproach}, where we present the full approach and numerical results for the self-energy. In \cref{sec:gauging}, we compare our findings for the dynamical structure factor, the dynamical spin conductivity, and the diffusion constant to Dyn-HTE for the isotropic nearest-neighbor Heisenberg model in two and three dimensions. In \cref{sec:application}, we apply the approach to an anisotropic model describing dipolarly interacting nuclear spins in CaF$_2$ and compare the results to experimental data. Finally, we conclude and provide an outlook in \cref{sec:conclusion}.

\section{Methodological Development}
\label{sec:development}

\subsection{Starting point}
\label{subsec:departure}

\begin{figure*}
    \centering
    \begin{subfigure}[c]{0.4\textwidth}
        \centering 
        \includegraphics[width=\textwidth]{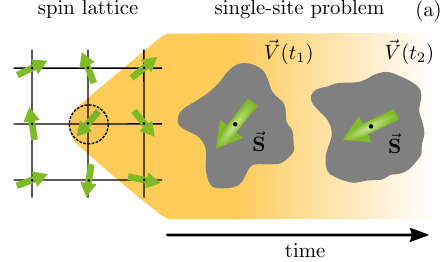}
    \end{subfigure}
    \begin{subfigure}[c]{0.59\textwidth}
        \centering
        \includegraphics[width=\textwidth]{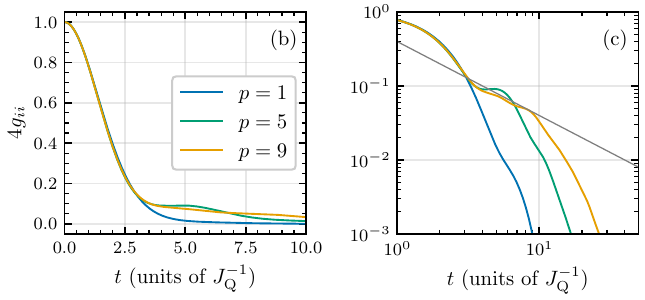}
    \end{subfigure}
    \caption{Accessing the local dynamics in a spin system using spinDMFT. (a) Single-site spinDMFT translates a spin lattice into a single-site problem with time-dependent Gaussian mean-field, illustrated here as a gray cloud. (b) Plot of the normalized spin autocorrelation $4g_{ii}(t) \coloneqq 4\langle \Sa_i(t) \Sa_i(0)\rangle$ by single-site spinDMFT (blue) and nl-spinDMFT (green and orange) in case of a Heisenberg model on a square lattice with nearest-neighbor couplings and $S=\frac12$. The cluster sizes for nl-spinDMFT are $p=5$ (nearest neighbors) and $p=9$ (nearest neighbors and next-nearest neighbors). The numerical errors from the finite time discretization and the sampling are below $\num{2e-3}$. (c) Same as (b), but in logarithmic representation. The gray line corresponds to a power law decay $\propto 1/t$, which would be expected for diffusive dynamics.}
    \label{fig:spinDMFT}
\end{figure*}

SpinDMFT is an approach to compute high-temperature spin autocorrelations in a spin lattice with large coordination number $z$. The basic idea is the following: the environment field of a spin behaves  classically for $z\to\infty$ because the relative commutators of the field components are suppressed \cite{stane13,graes21}. This allows us to replace the quantum operator of the environment with a classical variable, which we call the \emph{mean field} and take to have 
a relevant time dependence. Furthermore, each spin environment consists of a large number of spins, which can be shown to be weakly correlated for large $z$ \cite{graes21}. Hence, by the central limit theorem, the mean-field follows a Gaussian distribution for $z\to \infty$. This allows us to  replace the full lattice model by a single-site model describing a spin interacting with a dynamical Gaussian mean-field as illustrated in \cref{fig:spinDMFT}, panel (a). The moments of this mean-field can be straightforwardly linked to the spin's expectation values. This entails a self-consistency problem, which can be solved with negligible computational effort. Further details on the theoretical derivation and the numerical implementation can be found in \refcite{graes21}. 

In the following, we focus on hyper-cubic spin lattices with spins $S=\frac12$ and Heisenberg couplings according to
\begin{align}
    \oH &= \frac12 \sum_{i,j} J_{ij} \vS_i \cdot \vS_j, & J_{ii} &\equiv 0.
\end{align}
For this case, single-site spinDMFT reduces to the effective Hamiltonian
\begin{align}
    \oH^{\mf}(t) &= \cvV(t) \cdot \vS
\end{align}
along with the self-consistency conditions
\begin{subequations}
\begin{align}
    \overline{\cVa(t)} &= 0 \\
    \overline{\cVa(t)\cVb(0)} &= \delta^{\alpha\beta} \JQ^2 \expval{\Sa(t)\Sa(0)}
\end{align}
\end{subequations}
for the Gaussian mean-field. The energy scale is set by the quadratic coupling sum 
\begin{align}
    \JQ^2 &\coloneqq \sum_{j} J_{ij}^2 = 2 D J^2, 
    \label{eqn:quadcouplingsum}
\end{align}
where $D$ is the lattice dimension and $J$ is the nearest-neighbor coupling. 
The numerical solution of this self-consistency problem is depicted in \cref{fig:spinDMFT}, panel (b) and (c), as the blue line.

Since the time axis is scaled in inverse units of $\JQ$, this result is completely independent of the geometry of the lattice. This already hints at a limitation: the true autocorrelation of a spin lattice will depend on the geometry. This dependence is suppressed for very large coordination number $z$, but it is very relevant if we are interested in the propagation of spin correlations. For instance, for spin diffusion one expects the tail of the autocorrelation to follow a power law according to $\propto t^{-D/2}$ 
in $D\geq 2$  due to the increase of the spatial variance of a polarization distribution proportional to time. Single-site spinDMFT does not capture this behavior because it effectively describes the infinite-dimensional case with arbitrarily high exponent in the power law.

The fact that the computational effort of spinDMFT is so low allows us to  extend it to a cluster version, as is done in cluster spinDMFT (CspinDMFT \cite{graes23}) and non-local spinDMFT (nl-spinDMFT \cite{graes24}). These extensions can access spin correlations over short distances, and they generally capture the spin dynamics at short times more accurately. However, the long-time long-distance regime, which is  relevant for diffusion, is not accessible with reasonable computational effort. For example, a cluster calculation with $p=5$ spins in 2D (one central spin and all of its neighbors) is still insufficient to reproduce the expected power law tail, see \cref{fig:spinDMFT}. Note, however, that the result of nl-spinDMFT with $p=9$ does show approximate power law behavior, at least up to $t\approx 4/\JQ$. Still, these results are unsatisfactory for the description of large-scale propagation, which calls for a considerable methodological improvement. This is achieved by combining spinDMFT with the Mori-Zwanzig formalism. The motivation results from the fermionic DMFT \cite{georg96} where the key observation is that the self-energy becomes local for $z\to\infty$ \cite{mulle89a}. The Mori-Zwanzig formalism allows us to derive memory functions very similar to self-energies and we can indeed provide evidence that they become local. This will allow us to capture the behavior at all momenta based on 
local dynamic quantities.

We start the Mori-Zwanzig description by defining the operator scalar product
\begin{align}
    \opscalar{\oA_i}{\oA_j} &\coloneqq \frac1{d} \Tr(\oA_i^\dagger\oA_j),
\end{align}
where $d$ is the Hilbert space dimension. This expression corresponds physically to the high-temperature correlation between $\oA_i$ and $\oA_j$. Our focus lies on the two-point spin correlation function. 
In analogy to a retarded Green's function, we include a Heaviside function 
in its definition 
\begin{align}
    g_{ij}^{\alpha\beta}(t) &\coloneqq \Theta(t) \opscalar{\Sa_i(t)}{\Sb_j(0)}.
\end{align}
The Fourier transformed correlation reads
\begin{subequations}
\begin{align}
    f_{ij}^{\alpha\beta}(\omega) &\coloneqq -\im \int_{-\infty}^{\infty} \exp{\im \omega t} \, g_{ij}^{\alpha\beta}(t) \mathrm{d}t 
    \\
    & = \opscalar{\Sa_i}{\frac1{\omega-\Liouv}\Sb_j} \label{eqn:resolvent_definition}
\end{align}
\end{subequations}
where $\Liouv$ is the Liouville superoperator.
In case of the Heisenberg model, any off-diagonal correlation ($\alpha\neq\beta$) vanishes and the diagonal correlations are all equal. Hence, we will henceforth exclusively consider $\alpha=\beta$ and omit the upper index $\alpha\alpha$ at $g$ and $f$ for brevity.

Following the projection-operator method, the scalar product in \cref{eqn:resolvent_definition} is expressed in terms of a 
memory function which captures the dynamics in the orthogonal complement of the operator subspace  spanned by $\{\Sa_i\}$.
In matrix representation with respect to the site indices $i$ and $j$, we obtain
\begin{subequations}
\begin{align}
\label{eq:resolvent}
    \dul{f}(\omega) &= \frac{1}{\omega - \dul{M}^{(1)}(\omega)/N^{(0)}} N^{(0)}, 
    \\
    N^{(0)} &= \frac14.
\end{align}
\end{subequations}
The frequency-dependent matrix in the denominator is called memory function; it is given by
\begin{align}
    M^{(1)}_{ij}(\omega) &\coloneqq \frac1{N^{(0)}} \opscalar{\Sa_i}{\Liouv\mathcal{Q}^{(1)} \frac{1}{\omega-\mathcal{Q}^{(1)}\Liouv\mathcal{Q}^{(1)}} \mathcal{Q}^{(1)}\Liouv \, \Sa_j}.
\end{align}
We employ the superoperators
\begin{subequations}
\begin{align}
    \mathcal{P}^{(1)} &\coloneqq \frac{1}{N^{(0)}} \sum_{i} \left\vert \Sa_i \right)\left( \Sa_i \right\vert,
    \\
    \mathcal{Q}^{(1)} &\coloneqq 1-\mathcal{P}^{(1)},
\end{align}
\end{subequations}
to project operators to the subset of spin operators and to its orthogonal complement, respectively. The guiding idea is to first deal with the dynamics within the subset of spin operators while shifting the dynamics due to more complex operators into the memory function. This formalism is well established, so we do not delve deeper into its details except for a brief mathematical recap in \cref{app:morizwanzig}. We refer the reader to Refs.~\cite{Forster75,Viswa94} for more detailed information on the formalism.

The expression for $M^{(1)}_{ij}$ is of the same form as the definition of $f_{ij}$ in \cref{eqn:resolvent_definition}. The only difference is that $\Sa_i$ is replaced by $\mathcal{Q}^{(1)}\Liouv\Sa_i$ and the Liouvillian acts on the orthogonal operator space, 
where the operator set $\{\Sa_i\}$ has been projected out. Thus, we can apply the projection trick
again to $M^{(1)}_{ij}$. 
Iterating this procedure, the resolvent can be written as a continued fraction, see \cref{app:morizwanzig}.

Since we consider a translationally invariant model, it is convenient to pass to momentum space using the transformation
\begin{align}
    \vS_{\vck} = \frac{1}{\sqrt{N}} \sum_{i} e^{-\im \vck \vcr_i} \vS_i.
\end{align}
Then, the above matrices become diagonal and thereby simplify to momentum-dependent scalars. 
The continued fraction is recursively given by 
\begin{subequations}
\label{eqn:contfracmomentum}
\begin{align}
    f_{\vck}(\omega) &= M_{\vck}^{(0)}(\omega), & &\\
    M_{\vck}^{(n)}(\omega) &= \frac{1}{\omega - M_{\vck}^{(n+1)}(\omega)/ N_{\vck}^{(n)}}\, N_{\vck}^{(n)}, & n&\geq 0,
\end{align}
\end{subequations}
with
\begin{align}
    N^{(n)}_{\vck} &= \frac1{N} \sum_{i,j} \mathrm{e}^{\im\vck(\vcr_i - \vcr_j)} N^{(n)}_{ij}.%\opscalar{\oA_{\vck}^{(n)}}{\oA_{\vck}^{(n)}}.
    \label{eqn:coefficients_momentum_space}
\end{align}
Up to this point, no approximation has been made. The problem of computing the spin correlations directly has been shifted to computing the coefficients $N^{(n)}_{\vck}$. We present a calculation of the coefficients for small $n\leq 4$ in \cref{app:coefficients}. For instance, the first-order coefficient reads
\begin{subequations}
\begin{align}
    N^{(1)}_{\vck} &= 2 \left(N^{(0)}\right)^2 \JQ^2 \left(1-\gamma_{\vck}\right), \\
    \gamma_{\vck} &\coloneqq \frac{1}{D} \sum_{\alpha} \cos (k_{\alpha} a),
\end{align}
\end{subequations}
where $D$ is the real-space dimension, $\JQ$ is the quadratic coupling constant and $a$ is the lattice constant. As $n$ is increased, the calculation becomes increasingly laborious, so that it is only feasible for small $n$. Hence, the continued fraction has to be extrapolated or terminated in a physically justifiable way to be of any use. As an example, we refer to continued fractions occurring in Dyn-HTE \cite{burka26a,burka26b}, where the coefficients of continued fractions are extrapolated linearly
corresponding to imaginary parts that decrease exponentially \cite{petti85}. As we will elaborate below, we do not extrapolate, but terminate the continued fraction by a local self-energy, which we determine such that the autocorrelation of spinDMFT is reproduced.

\begin{figure*}[ht]
    \centering
    \includegraphics[width=\textwidth]{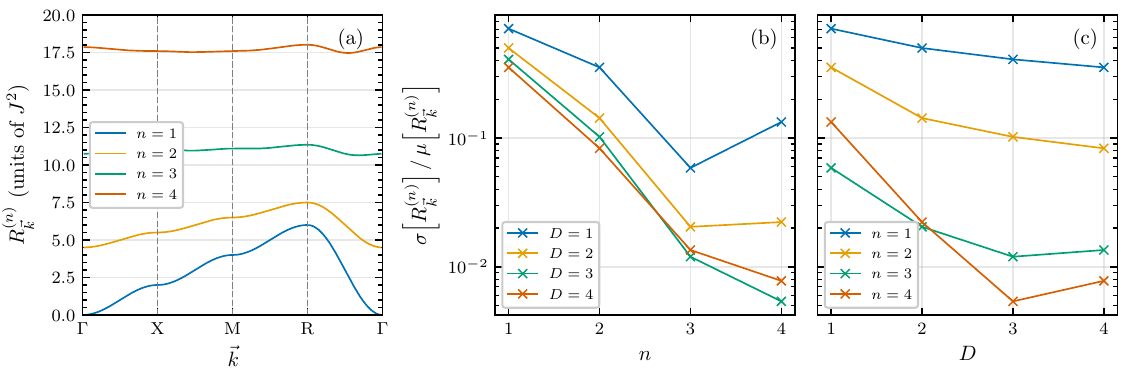}
    \caption{Momentum dependence of the coefficient ratios $R_{\vck}^{(n)}$. (a) Momentum dependence of $R_{\vck}^{(n)}$ along a path in the  Brillouin zone for a 3D simple cubic lattice. As the termination order $n$ is increased, the lines become flatter and flatter. (b) Standard deviation normalized by the average of $R_{\vck}^{(n)}$ over the full Brillouin zone versus $n$ for various dimensions $D$. 
    (c) Same as (b), but with the dimension $D$ on the x-axis.}
    \label{fig:contfrac_coeff_ratios}
\end{figure*}

It is useful to rewrite the recursion formula according to 
\begin{subequations}
\begin{align}
    f_{\vck}(\omega) &= N^{(0)} \Sigma_{\vck}^{(0)}(\omega), & &\\
    \Sigma_{\vck}^{(n)}(\omega) &= \frac{1}{\omega - \Sigma_{\vck}^{(n+1)}(\omega) R_{\vck}^{(n+1)}}, & n&\geq 0, \label{eqn:recursion_sigma_b}
\end{align}
\end{subequations}
with 
\begin{subequations}
\begin{align}
    \Sigma_{\vck}^{(n)}(\omega) &\coloneqq M_{\vck}^{(n)}(\omega) / N_{\vck}^{(n)}, \\
    R_{\vck}^{(n)} &\coloneqq N_{\vck}^{(n)} / N_{\vck}^{(n-1)}.
\end{align}
\end{subequations}
The coefficients $R_{\vck}^{(n)}$ define the continued fraction and determine its properties \cite{petti85}. They exhibit a very interesting momentum behavior which decreases considerably with the depth $n$ of the continued fraction. This is illustrated for $D=3$ in \cref{fig:contfrac_coeff_ratios}, panel (a), for a typical path in the Brillouin zone. A similar behavior is observed in other 
dimensions as well. In panel (b), the standard deviation of $R_{\vck}^{(n)}$ is plotted normalized to its average over the entire Brillouin zone. For all dimensions $D\in \{1,2,3,4\}$, the normalized standard deviation decreases rapidly until $n=3$. At $n=4$, it still decreases for $D=3$ and $D=4$, stays approximately constant for $D=2$, and increases for $D=1$. Overall, the dependence decreases with the dimension, as can be seen in panel (c). The decrease is not fully monotonic, but the trend is still clear.

This behavior has been expected from mean-field arguments. If the dimension or the coordination number is increased, the dynamics become more local and, thus, less momentum dependent. Hence, these numerical observations strongly suggest that it is a well-justified approximation to omit the momentum dependence of the remaining, deeper part of the continued fraction if $n$ and $D$ are sufficiently large. We stress that the relative standard deviation is of the order of or less than a percent for $D,n\geq 2$. This locality is what we will exploit in the following.

\subsection{Full approach}
\label{subsec:fullapproach}

Motivated by the above considerations, we terminate the continued-fraction expansion by a local dynamic self-energy without momentum dependence. This approximate termination can be applied at any order $n$ of the continued fraction. We label the self-energy for the termination at order $n$ by $\Sigma^{(n)}(\omega)$.  For clarity, we provide the first three orders explicitly
\begin{subequations}
\begin{align}
    f_{\vck}^{(1)}(\omega) &= \frac{1}{\omega - \Sigma^{(1)}(\omega) R^{(1)}_{\vck} } \, N^{(0)}, \label{eqn:resolvent_of_k_1} \\
    f_{\vck}^{(2)}(\omega) &= \frac{1}{\omega - \frac1{\omega - \Sigma^{(2)}(\omega) R^{(2)}_{\vck}} R^{(1)}_{\vck} } \, N^{(0)}, \label{eqn:resolvent_of_k_2} \\
    f_{\vck}^{(3)}(\omega) &= \frac{1}{\omega - \frac1{\omega - \frac1{\omega-\Sigma^{(3)}(\omega)R^{(3)}_{\vck}} R^{(2)}_{\vck}} R^{(1)}_{\vck} } \, N^{(0)}. 
    \label{eqn:resolvent_of_k_3}
\end{align}
\end{subequations}

\begin{figure*}
    \centering
    \includegraphics[width=0.75\textwidth]{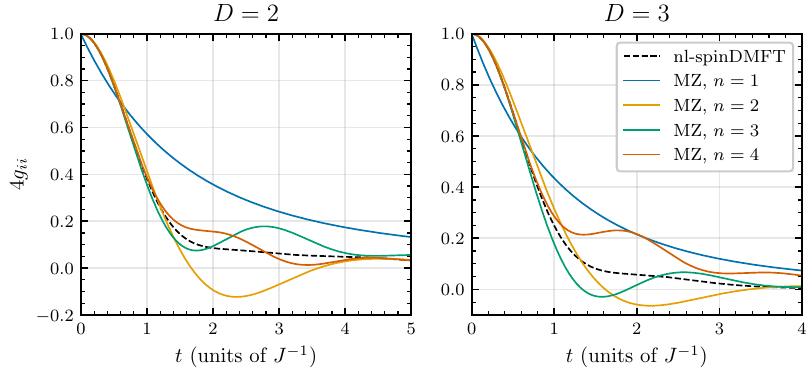}
    \caption{Spin autocorrelations in the time domain resulting from the continued fraction terminated by a constant self-energy $J\,\Sigma^{(n)}=-0.3\im$. The left panel shows the result for $D=2$ and the right panel for $D=3$. Different colors of the solid lines correspond to different termination orders $n$. The dashed lines represent the spin autocorrelation from nl-spinDMFT for comparison considering the cluster sizes $p=9$ ($D=2$) and $p=7$ ($D=3$).}
    \label{fig:autocorr_constself}
\end{figure*}

To underline the importance of keeping the frequency dependence, we consider a constant self-energy $\Sigma^{(n)}= \im \Sigma_0$ with $J\,\Sigma_0\in \mathbbm{R}^-$ as a test and plot the resulting spin autocorrelation in the time domain in \cref{fig:autocorr_constself} for different orders. The result by nl-spinDMFT is shown for comparison by the dashed line. Indeed, the continued-fraction results approach the one by nl-spinDMFT as $n$ is increased. However, the convergence is extremely slow. Even for the highest order, $n=4$, a decent agreement is only obtained for very small times $tJ\lessapprox 1$. At larger times, the constant imaginary self-energy generates nonphysical oscillations. The precise shape of these oscillations can be altered by changing $\Sigma_0$, but it is not possible to remove them. Hence, we conclude that the frequency dependence of the self-energy needs to be taken into account. The remaining challenge is to find a systematic method for determining this frequency dependence from first principles.

\begin{figure*}
    \centering
    \includegraphics[width=0.9\linewidth]{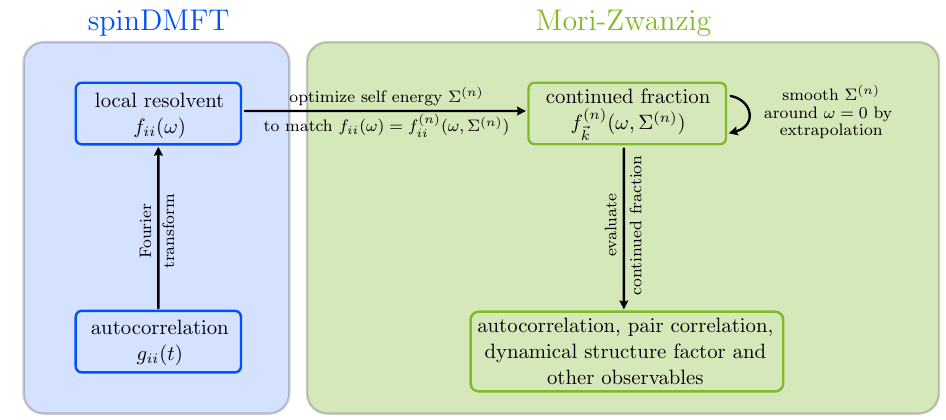}
    \caption{Algorithm to obtain non-local observables using a combination of spinDMFT and the Mori-Zwanzig formalism. }
    \label{fig:scheme}
\end{figure*}

We provide a sketch of the full procedure in \cref{fig:scheme}. The starting point is the spin autocorrelation function, which can be  calculated efficiently by spinDMFT. Its temporal Fourier transform, see \cref{eqn:resolvent_definition}, is related to the frequency and momentum-dependent resolvent \eqref{eq:resolvent} by 
\begin{align}
    f_{ii}(\omega) &= \frac1{N} \sum_{\vck} f_{\vck} (\omega).
    \label{eqn:resolvent_momentum_space}
\end{align}
This allows the following general strategy. We choose the self-energy of the terminated resolvent using a suitable optimization method such that the resolvent matches the input from spinDMFT
as closely as possible, i.e.,
\begin{subequations}
\begin{align}
    \frac1{N} \sum_{\vck} f_{\vck}^{(n)}\left(\omega,\Sigma^{(n)}(\omega)\right) &= f_{ii}^{(n)}\left(\omega,\Sigma^{(n)}(\omega)\right) 
    \\
     & \stackrel{!}{=} f^{\text{input}}_{ii}(\omega).
\end{align} 
\end{subequations}

At each order of the continued fraction, the self-energy represents a causal Green's function of its own. Hence, it fulfills the Kramers-Kronig relations linking its imaginary part and its real part. 
Since it is crucial to preserve causality, only one of them can be chosen freely; we go for the 
imaginary part of the self-energy proceeding as follows:
\begin{enumerate}[label=\alph*.]
    \item Start with an initial guess for $\realpart \Sigma^{(n)}(\omega)$ which can be quite
    crude, e.g., set it to zero everywhere.
    \item Determine $\imagpart \Sigma^{(n)}(\omega)$ by minimizing the functional
    \begin{align}
        \Phi(\omega) \coloneqq \left|f_{ii}^{(n)}\left(\omega,\Sigma^{(n)}(\omega)\right) - f^{\text{input}}_{ii}(\omega)\right|
        \label{eqn:Phi}
    \end{align}
    for every value of  $\omega$ considering the $\realpart \Sigma^{(n)}(\omega)$ fixed.
    \item Compute the causally consistent $\realpart \Sigma^{(n)}(\omega)$ from 
    $\imagpart \Sigma^{(n)}(\omega)$ using the Kramers-Kronig relation. 
    Go back to step b. or terminate if the result has not changed within some tolerance.
\end{enumerate}
In this way, we are searching for an appropriate self-energy in the reduced space of causal functions, which is the only way to warrant causality. The numerical stability of the minimization can be improved by enforcing the symmetry and non-positivity of $\imagpart \Sigma^{(n)}(\omega)$ as well as the anti-symmetry of $\realpart \Sigma^{(n)}(\omega)$, since these properties hold rigorously by definition. Further numerical details such as the numerical evaluation of the Kramers-Kronig relation can be found in \cref{app:numerics}.

There are two main choices in the determination of the self-energy. The first and obvious one is the 
order $n$. The second one is which input spin autocorrelation one uses. 
It can be computed by single-site spinDMFT, but one can expect more accurate results if a cluster calculation is used to compute the autocorrelation because this includes effects of the geometry of the spin system with finite coordination number. We will see that the relatively small differences between single-site spinDMFT and nl-spinDMFT 
influence the resulting self-energy. To indicate which autocorrelation has been used to determine the self-energy, we introduce a second upper index $p$ for the cluster size. For example, the self-energy 
$\Sigma^{(2,1)}(\omega)$ corresponds to a second-order termination of the continued fraction based on an autocorrelation from single-site spinDMFT (cluster size $p=1$) as input. 

An analysis of the convergence with respect to the termination order $n$ and the cluster size $p$ 
of the input is provided in \cref{app:convergence}. Increasing the input cluster size improves the numerical stability and presumably enhances the accuracy of the result. Therefore, we generally try to choose $p$ as large as possible. Increasing the termination order $n$ should, in principle, also enhance the accuracy because a larger order increases the amount of exact geometrical information included
in the resolvent. However, the determination of $\Sigma^{(n)}(\omega)$ depends more and more on precise details of the input autocorrelation as $n$ is increased; this is studied
in \cref{app:convergence}. If the order $n$ is chosen too large, the algorithm becomes unstable due to numerical and systematic errors in the input autocorrelation. We conclude that there is a sweet spot between small and large $n$ where $n$ is large enough to profit best
from the information in the continued fraction and, at the same time, $n$ is still small enough to ensure stability of the algorithm to determine the self-energy. One way to determine the sweet spot, i.e., the optimal $n$, is to consider the convergence of the 
self-energy with respect to $p$, see \cref{app:convergence}. If the self-energies at given $n$ for two different values of $p$ are close to each other the whole algorithm appears to be stable and this value of $n$ can be used.
For larger values of $n$, we find larger deviations between the self-energies at increasing values of
$p$ indicating a certain instability of the algorithm and advising us to resort to the smaller
values of $n$.

\begin{figure*}
    \centering
    \includegraphics[width=0.75\textwidth]{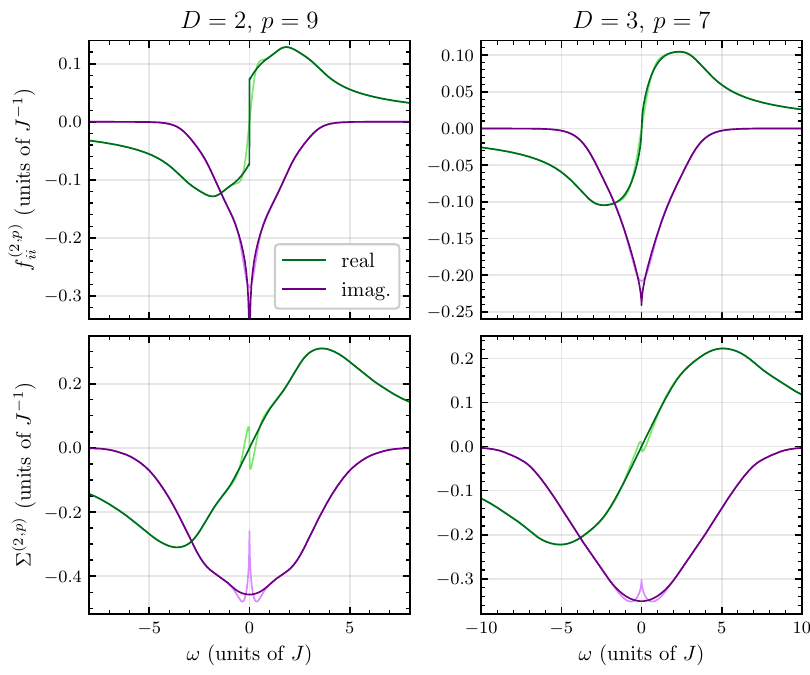}
    \caption{Upper panels: Local resolvents $f_{ii}(\omega)$ according to nl-spinDMFT considering a cluster size of $p=9$ in 2D and $p=7$ in 3D. The light-colored line corresponds to the result from nl-spinDMFT. With the appropriately determined self-energy, the autocorrelations match almost perfectly so that no deviation can be discerned by the bare eye. The maximum deviation appears close to the artifact at $\omega=0$ and is about $\num{6e-3}$ in $D=2$ and about $\num{1e-3}$ in $D=3$. The average errors are 2-3 orders of magnitude smaller. Lower panels: Plot of the corresponding self-energies $\Sigma^{(2,p)}(\omega)$ as light-colored lines. If we remove the notches in the self-energies by extrapolating to $\omega=0$ smoothly with a parabolic fit, we obtain the solid lines for the self-energies given in the lower row; for details see the main text. The ensuing autocorrelations change slightly relative to the initial input; they are displayed in the upper row by the solid lines.}
    \label{fig:Sigma_And_Resolvent}
\end{figure*}

In the upper panels of \cref{fig:Sigma_And_Resolvent}, we show the Fourier transformed autocorrelations computed by nl-spinDMFT for a cluster size of $p=9$ in 2D and $p=7$ in 3D as light-colored lines. The cluster in 3D includes the central spin and its nearest neighbors. In 2D, it includes the nearest and next-nearest neighbors. Determining the self-energy requires us to evaluate momentum sums numerically, for which we define a finite lattice with periodic boundary conditions. We consider $L=50$ sites per direction, so that the total number of sites is given by $N=L^D$. The momentum grids are constructed equidistantly with a shift $\Delta\vck = \pi/(La)$ in all directions such that the numerically problematic point $\vck=0$ is not sampled. We always check that the momentum grid is sufficiently fine to retrieve the thermodynamic limit. Once the coefficient ratios $R_{\vck}^{(n)}$ are computed for the sampled momenta, the strategy described in the beginning of this section can be applied. The determined self-energies for the termination order $n=2$ are shown in the two lower panels as light-colored lines. The results for $D=2$ and $D=3$ are very similar
in \cref{fig:Sigma_And_Resolvent}. The imaginary part shows a bulbous negative peak, which tends to zero for increasing $|\omega|$. This is not surprising since the same behavior is observed for the imaginary part of the resolvent. In addition, the peak contains a small notch at 
$\omega=0$, which is more pronounced in $D=2$ than in $D=3$. What is the origin of this and what physical behavior does it represent?

We recall that neither spinDMFT nor the cluster extensions capture the long-time tail of the autocorrelation correctly. This implies that the results for the resolvent and  self-energy around $\omega=0$ do not reflect the true physical behavior. For example, in $D=2$, the autocorrelation is expected to decay as $1/t$ for diffusive dynamics, which would imply a logarithmic divergence in the imaginary part and a jump in the real part of its Fourier transform. This is not observed in the light-colored lines in the panels of the upper row in \cref{fig:Sigma_And_Resolvent}. Hence, the deviation of having incorrect tails propagates to a deviation around $\omega=0$ in the resolvent and eventually in the self-energy. The conceptual origin of this deviation is the finite size of the cluster from which the autocorrelations are deduced.

The following solution for this issue suggests itself and will be justified \textit{a posteriori}.
We remove the artifact at zero frequency by extrapolating the self-energy to $\omega=0$ smoothly. This strategy is motivated by two observations. First, the notch becomes increasingly sharper if the input autocorrelation is generated with a larger cluster. This indicates that the notch would vanish if the true autocorrelation were available. Second, if the system exhibits diffusive dynamics, the diffusion propagator needs to result from the momentum dependent resolvent in the limit of vanishing momentum and vanishing frequency. Thus, these limits must properly exist, which requires that the self-energy is analytic, see also the next section.

A straightforward way to smooth the notch is to extrapolate it with a parabola, which replaces the imaginary part in a symmetric interval around $\omega=0$. In total, this implies three free parameters, namely, the connection point 
$|\omega_{\text{conn}}|$, the curvature, and the offset. The connection point should be larger than some minimum value 
$|\omega_{\text{conn},\min}|$ to ensure that the artifact is fully removed. Still, three conditions are needed to define the extrapolation. We eliminate two parameters by imposing that the self-energy and its derivative should be continuous at $|\omega_{\text{conn}}|$. In principle, one could also impose that the second derivative is continuous, but this can lead to overfitting since the exact shape of the self-energy around $\omega=0$ is unknown. Fitting the second derivative may render the extrapolation at $|\omega_{\text{conn}}|$ a bit more accurate at the cost of being less accurate at $\omega=0$. A more promising strategy is to determine the last free parameter by  an analytic sum rule. As we show in \cref{subapp:extrapolation}, the area under $\imagpart\Sigma^{(n)}$ is given by $-\pi$. Hence, the parabola is chosen such that this sum rule is fulfilled. 
More information on the smoothing procedure is given in \cref{app:numerics}. The resulting smoothed imaginary parts are shown in the lower panels of \cref{fig:Sigma_And_Resolvent} as solid lines as are the corresponding real parts obtained from the Kramers-Kronig relation.

\begin{figure*}
    \centering
    \includegraphics[width=0.75\textwidth]{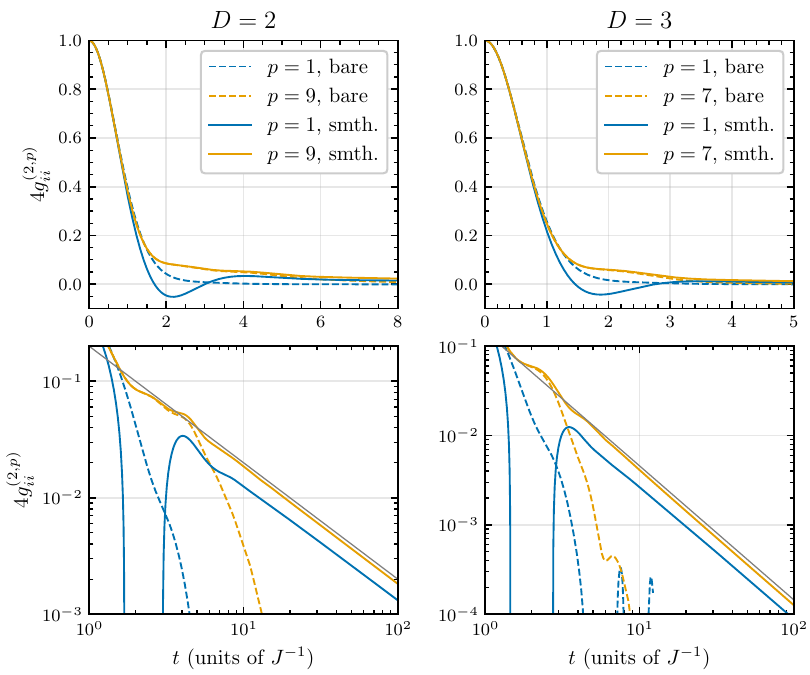}
    \caption{Normalized spin autocorrelation in the time domain. The upper panels show the linear representation of the autocorrelation versus the time for two different cluster sizes $p$ in two (left) and three (right) dimensions. The dashed lines correspond to the bare results by single-site spinDMFT/nl-spinDMFT and the solid lines to the data after smoothing the notch in the self-energy. Lower panels: Same as the upper panels, but in double-logarithmic representation. The light-gray line corresponds to the diffusive long-time behavior $\propto t^{-D/2}$ underlining that the autocorrelation obtained from the smoothed self-energy shows the expected power law tail.}
    \label{fig:autocorr_upd}
\end{figure*}

The extrapolated self-energy can be used to recompute the resolvent $f_{ii}(\omega)$ and upon Fourier transform obtain an updated autocorrelation, which is depicted in \cref{fig:autocorr_upd} in linear and double-logarithmic representation. Here, a very striking observation can be made: A smooth self-energy leads to the correct expected power law tails of the autocorrelation, namely $1/t$ in $D=2$ and $1/t^{3/2}$ in $D=3$. This retrieval of a key feature of diffusion strongly corroborates the advocated procedure to smooth the self-energy by extrapolation and justifies our strategy \emph{a posteriori}. 
In \cref{app:smoothness_and_diffusion}, we show analytically that the analyticity of the self-energy is a sufficient condition for spin diffusion in all orders including the power law tails in time.

The self-energy obtained in this way provides a justified approximation for the resolvent at any momentum and frequency. In fact, it provides us with complete information on the fully general propagation of correlations  in the studied spin systems. It allows us, amongst others, to access the dynamical structure factor, the spin conductivity, as well as the diffusion constant, as we show in the following sections.

\section{Gauging the Results}
\label{sec:gauging}

In this section, we provide benchmarks of the method by comparing it to results obtained by a different independent approach called Dyn-HTE relying on an expansion in the inverse temperature  \cite{burka26a,burka26b}.
This unbiased semi-analytical approach is not hampered by ill-conditioned analytic continuation because this step is achieved analytically. At infinite temperature, the results are particularly stable, although they still depend on an expansion in the exchange coupling $J$.

\begin{figure*}
    \centering
    \includegraphics[width=0.85\textwidth]{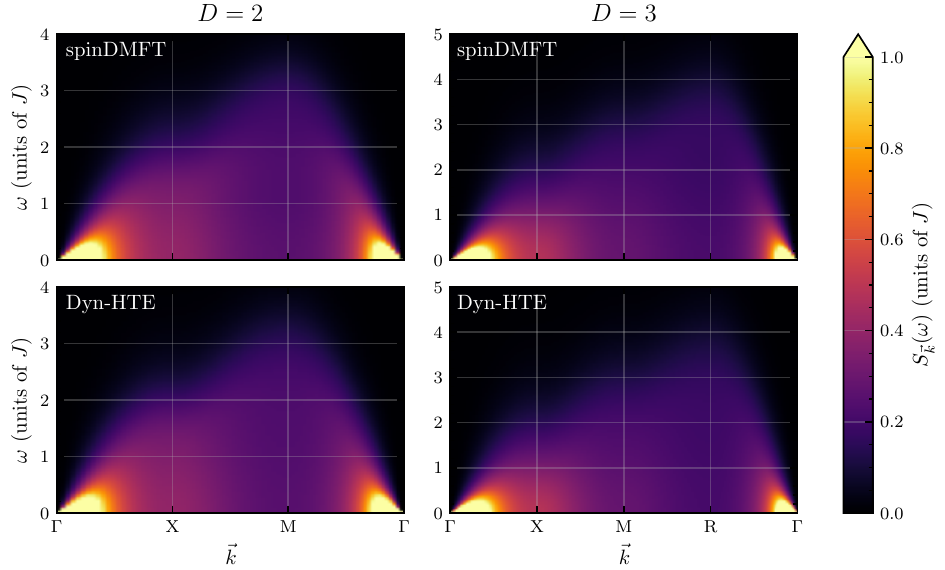}
    \caption{Upper panels: Dynamical structure factor from spinDMFT computed from the local self-energy $\Sigma^{(2,9)}$ in 2D and $\Sigma^{(2,7)}$ in 3D according to \cref{eqn:DSF}. The data is displayed along  a path connecting 
    the high-symmetry points of the Brillouin zone. The high-symmetry points are $\Gamma=\vec{0}$, $\mathrm{X}=\frac{\pi}{a}\vec{e}_x$, $\mathrm{M}=\frac{\pi}{a}(\vec{e}_x +\vec{e}_y)$ and in 3D also $\mathrm{R}=\frac{\pi}{a}(\vec{e}_x +\vec{e}_y +\vec{e}_z)$. Lower panels: Benchmark result obtained by Dyn-HTE \cite{burka26a,burka26b,tuebprivcomm}.}
    \label{fig:DSF}
\end{figure*}

\begin{figure*}
    \centering
    \includegraphics[width=0.75\textwidth]{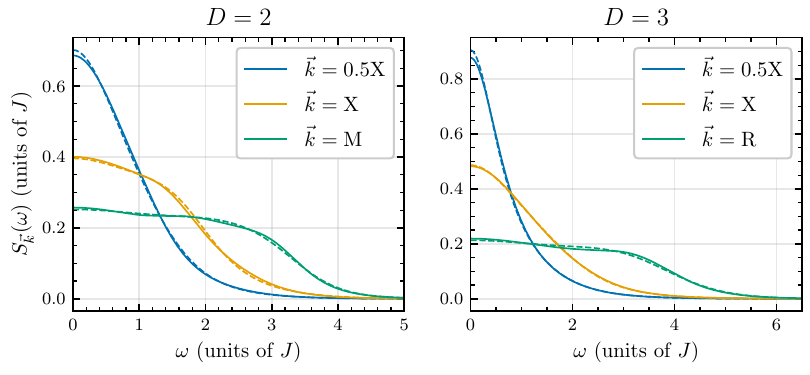}
    \caption{Constant momentum cuts of the data in \cref{fig:DSF} to illustrate the quantitative agreement between the extrapolated spinDMFT data (solid lines) and the data from Dyn-HTE \cite{burka26a,burka26b,tuebprivcomm} (dashed lines) for the Heisenberg model in 2D and 3D. The fractions of the points indicated in the legend refer to the fraction of the vector indicating the respective point. 
    We used $L=52$ instead of $L=50$ in order to sample the respective momentum points.}
    \label{fig:DSF-cuts}
\end{figure*}

First, we consider the dynamical structure factor (DSF),
which is defined as the Fourier transformation of the spin correlations in space and time 
\begin{align}
    S_{\vck}(\omega) &\coloneqq \int_{-\infty}^{\infty} \mathrm{e}^{\im\omega t} \opscalar{\Sz_{\vck}(t)}{\Sz_{\vck}(0)} \mathrm{d}t = - 2\imagpart f_{\vck}(\omega). 
    \label{eqn:DSF}
\end{align}
In the definitions of this article, the DSF is given by the imaginary part of the resolvent. We plotted it for a path along the high-symmetry points of the Brillouin zone in the upper panels of \cref{fig:DSF} for $D=2$ and $D=3$. We used a grid of linear size $L=50$, i.e., with $L^D$ points, as before. In contrast to before, these points are not shifted by half an increment $\Delta \vec{k}$ in order to follow the path through the high-symmetry points exactly. The corresponding data by Dyn-HTE are shown in the panels in the lower row. The data of the two methods agree perfectly well in two and three dimensions. In these color plots, no deviations are discernible. To illustrate the agreement more quantitatively, \cref{fig:DSF-cuts} displays three representative cuts at constant momenta showing excellent agreement. This corroborates the proposed algorithm to combine the analytic Mori-Zwanzig formalism with spinDMFT. The reason for the small remaining deviations, especially at $\omega=0$, is not entirely clear. It could be attributed to the fact that the artifact in the self-energy at $\omega=0$ is extrapolated by a parabola, while the exact functional behavior is not known. However, it is also possible that the extrapolations used in Dyn-HTE imply a certain lack of accuracy.

We mention that the 2D results for $p=9$, $n=3$ match the data from Dyn-HTE even better than for $n=2$. However, since we observe a notable deviation between $p=5$ and $p=9$ for this order, see \cref{fig:Sigma_inputconv} (lower right panel), it is unclear how close this result is to the bulk limit $p\to\infty$. Hence, we cautiously stick to the second order.

The DSF essentially contains full information about the propagation of correlations at all momenta and frequencies. It can be measured by scattering techniques such as inelastic neutron scattering, provided suitable samples are available. Focusing on low frequencies and momenta allows one to investigate the crossover from microscopic spin dynamics to spin diffusion and to determine the diffusion constant as it appears in Fick's law. We note that considering these limits is far from trivial since the DSF contains a singularity at $\omega=0$, $\vck=\vec{0}$. Consequently, a good agreement in the DSF does not necessarily imply that spin diffusion is equally well captured. We therefore perform an explicit benchmark regarding spin diffusion in the following.

The formula for the diffusion constant is derived in linear-response theory. To this end, the spin system is considered to be subject to a small spatially varying magnetic field so that gradients of the polarization occur. At $t=0$, the field is turned off so that the polarization equilibrates. Hydrodynamic arguments \cite{Forster75,kopie93} are employed to derive the dynamical response function in the regime of low momenta and frequencies, i.e., the diffusion propagator. For the fully isotropic case, its imaginary part is given by 
\begin{align}
    \mathcal{G}_{\vck}(\omega) &= \chi \frac{\mathcal{D}k^2 \omega}{\omega^2 + (\mathcal{D}k^2)^2},
\end{align}
where $\mathcal{D}$ is the diffusion coefficient and $\chi$ the static susceptibility given by 
$\chi=\beta N^{(0)}$ in leading order at high temperatures. According to the fluctuation-dissipation theorem \cite{ricka80}, 
the diffusion propagator is linked to the DSF by
\begin{align}
    S_{\vck}(\omega) &= \frac{2}{1-\mathrm{e}^{-\beta\omega}}  \mathcal{G}_{\vck}(\omega) = \frac{2\chi}{1-\mathrm{e}^{-\beta\omega}}\frac{\mathcal{D}k^2 \omega}{\omega^2 + (\mathcal{D}k^2)^2}.
    \label{DSF_spin_diffusion}
    %\sigma_{\vck}(\omega) &= \omega (1-\mathrm{e}^{-\beta\omega}) \pi S_{\vck}(\omega)/k^2 (umstellen).
\end{align}
The DSF, in turn, is related to the spin conductivity through
\begin{align}
    \sigma_{\vck}(\omega) &\coloneqq \frac{\beta}{2} \frac{\omega^2}{k^2} S_{\vck}(\omega).
\end{align}
Taking the low-momentum, low-frequency limits of the spin conductivity yields \cite{Forster75}
\begin{align}
    \mathcal{D}\chi &\coloneqq \lim_{\omega\to 0} \lim_{k \to 0} \sigma_{\vck} (\omega).
\end{align}
We note that the spin conductivity can be written in terms of an expectation value of a product of current operators 
\begin{align}
    \op{S}^{\mathrm{ZQ}}_{ik} &\coloneqq -\im \frac{J}{2} \left( \Sp_i\Sm_k - \Sm_i\Sp_k\right).
\end{align}
In the high-temperature limit, we have
\begin{align}
    \sigma_{\vck}(\omega) &\propto \int_{-\infty}^{\infty} \mathrm{d}t \, \frac1{N} \sum_{\substack{i\\<k,i>\\<l,i>}} \mathrm{e}^{\im \omega t - \im \vck \cdot \vec r_i} \expval{\op{S}^{\mathrm{ZQ}}_{ik}(t) \op{S}^{\mathrm{ZQ}}_{0l} }.
\end{align}
This is very similar to what is known as a perturbation treatment of spin diffusion in NMR nomenclature, where the \enquote{zero-quantum line} determines the efficiency of spin diffusion \cite{suter85,ernst98,graes26b}. An important difference is that the concept of the zero-quantum line is mostly used to describe diffusion between two spectrally separated spins. The spin conductivity, in turn, can be considered a generalization to spatial spin diffusion.

On hypercubic lattices with directional isotropy, one can replace the general limit of $k$ by a limit of $k_x$ setting the other components of the momentum to zero. This simplifies the evaluation of the formula below. Then, the diffusion constant is given by
\begin{align}
    \mathcal{D} &= \lim_{\omega\to 0} \lim_{k_x \to 0} \frac{\sigma_{\vck=k_x\vec{e}_x}(\omega)}{\chi}.
    %\mathcal{D} &= - \frac1{N^{(0)}}  \lim_{\omega\to 0} \lim_{k_x \to 0} \frac{\omega^2}{k_x^2} \imagpart f_{\vck = k_x \vec{e}_x} (\omega).
\end{align}
This equation can be evaluated numerically, but it is  by far more robust, faster and thus advantageous
to insert the analytical expressions for the resolvents. For the second-order termination, we derive
\begin{align}
    \frac{\sigma^{(2)}_{\vck=\vec 0}(\omega)}{\chi J a^2} &= \frac{-J \,\imagpart \Sigma^{(2)}(\omega) \frac{c_{2}}{N^{(0)}}}{\big(\omega - J \,\realpart \Sigma^{(2)}(\omega) \frac{c_2}{c_1}\big)^2 + \big(J \,\imagpart \Sigma^{(2)}(\omega) \frac{c_2}{c_1}\big)^2},
\end{align}
and, eventually,
\begin{align}
    \frac{\mathcal{D}^{(2)}}{J a^2} &= \frac{c_{1}^2}{N^{(0)}c_2} \left( - J \, \imagpart \Sigma^{(2)}(0) \right)^{-1},
    \label{eqn:DiffConst2}
\end{align}
with
\begin{align}
    c_n &\coloneqq \frac{1}{J^{2n}a^2} \lim_{k_x\to 0} \frac{N^{(n)}_{\vck=k_x\vec{e}_x}}{k_x^2}.
    \label{eqn:coeffs_c}
\end{align}
The coefficients $c_n$ and the formulas for other termination orders $n$ are provided in \cref{app:diffusion_termination_orders}.

\begin{figure*}
    \centering
    \includegraphics[width=0.75\textwidth]{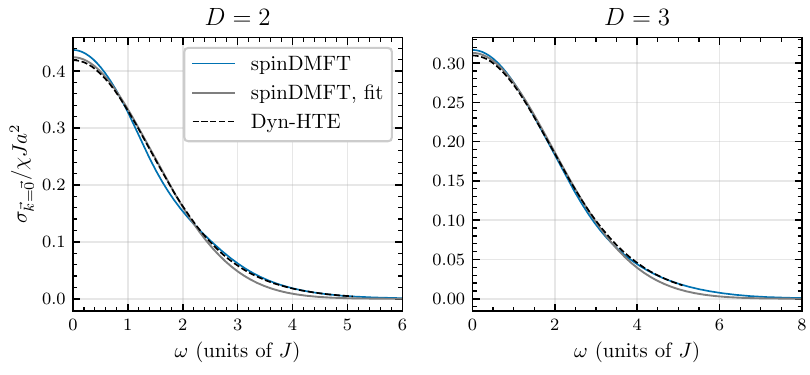}
    \caption{Dynamic spin conductivity at $\vec{k}=0$ for order $n=2$ 
    and nl-spinDMFT cluster size $p=9$ and $p=7$ for $D=2$ (left) and $D=3$ (right), respectively. 
    The gray solid line corresponds to a Gaussian fit and the dashed black line to the benchmark result by Dyn-HTE \cite{fitzn26,tuebspindiff,tuebprivcomm}.}
    \label{fig:conductivity}
\end{figure*}

In \cref{fig:conductivity}, the dynamic spin conductivity is plotted versus the frequency at zero momentum. The agreement with Dyn-HTE is excellent in $D=3$ and very good in $D=2$ as has also been observed for the other momentum cuts in \cref{fig:DSF-cuts}. It is remarkable how close the shape of the conductivity is to a Gaussian. We emphasize that we do not assume this form beforehand, as is often done in the older literature on spin diffusion \cite{benne65,kopie93,bonca95}. 
In the advocated approach, as in Dyn-HTE, the shape of the conductivity is the unbiased result of the calculation.

The diffusion constants can be simply read off the zero-momentum spin conductivity at $\omega=0$. We summarize the results in \cref{tab:diffusion_constants}. Analogous to the spin conductivities, the agreement with Dyn-HTE is very good. The diffusion constants deviate by less than $\SI{5}{\percent}$. All these successful benchmark results
justify the proposed approach of combining spinDMFT and the Mori-Zwanzig formalism and illustrate its
promising performance. Encouraged by these findings, we pass on to a challenging application of the approach
for an anisotropic system with long-range dipolar interactions.

\begin{table}[h]
\begin{tabular}{|c|c|c|}
    \hline
    $D$ & $\mathcal{D}^{(2,p)} / Ja^2$ & $\mathcal{D}^{\mathrm{Dyn-HTE}}/Ja^2$ \\
    \hline
    2 & 0.437 & 0.419\\
    3 & 0.317 & 0.310\\
    \hline
\end{tabular}
\caption{Resulting diffusion constants for the Heisenberg model in two and three dimensions considering termination order $n=2$ and input cluster sizes $p=9,7$ for $D=2,3$, respectively. The right column shows the result from Dyn-HTE \cite{fitzn26,tuebspindiff,tuebprivcomm}.}
\label{tab:diffusion_constants}
\end{table}

\section{Application of the method}
\label{sec:application}

In this section, we apply the formalism to a realistic system for which experimental data with high signal-to-noise ratio are available. Calcium fluoride, CaF$_2$, is a common test substance in NMR spectroscopy. The fluorine isotope $^{19}$F is abundant to $\SI{100}{\percent}$  and carries a nuclear spin of $S=\frac12$. The nuclear spins are arranged in a simple cubic lattice and under a strong magnetic field, they interact with each other through the secular, homonuclear dipolar Hamiltonian
\begin{subequations}
\begin{align}
    \oH &= \frac12 \sum_{i,j} d_{ij} \left( 3\Sz_i \Sz_j -  \vS_i \cdot \vS_j\right), \\
    d_{ij} &\coloneqq \frac{\mu_0 \gamma^2\hbar}{4\pi r_{ij}^3}\frac{1-3 \left( \nB \cdot \vec{r}_{ij}/r_{ij} \right)^2}{2},
\end{align}
\end{subequations}
which results from the rotating-wave approximation in the interaction picture. Here, $\gamma$ is the gyromagnetic ratio, $\vec{r}_{ij}$ denotes the distance vector between the spins and $\nB$ is the orientation vector of the magnetic field. The $z$ component of the spin is aligned along $\nB$. We consider three directions of the magnetic field with respect to the crystal axis system, for which an overview is given in \cref{tab:CaF_directions}. For the table and for later purposes, we defined the energy scale
\begin{align}
    J &\coloneqq \frac{\mu_0 \gamma^2\hbar}{4\pi a^3} \approx \SI{33.083}{\kilo\hertz}.
    \label{eqn:CaF_J}
\end{align}
We stress that, due to the small value of the gyromagnetic ratio, the nuclear Zeeman and dipolar energy are almost always several orders of magnitude smaller than the thermal energy, even when the system is cooled down to cryogenic temperatures. This makes the infinite-temperature assumption perfectly valid for the examples below.

\begin{table}[h]
\centering
    \begin{tabular}{|c|c|c|c|}
    \hline
    $[hkl]$ & $N_{\text{trunc}}$ & $\JQ/J$ & $J_{\text{Q,trunc}}/J$ \\
    \hline
    {[100]} & 376 & 1.8274 & 1.8256 \\
    {[110]} & 1024 & 1.1250 & 1.1239 \\
    {[111]} & 2208 & 0.7579 & 0.7571 \\
    \hline
    \end{tabular}
\caption{Overview of the considered directions of the magnetic field with respect to the crystal axis system. The columns contain the Miller indices, the number of the considered strongest couplings per spin, the total quadratic coupling constant and the quadratic coupling constant after truncation of the small couplings. The coupling constants are given in units of $J$, which is provided in \cref{eqn:CaF_J}.}
\label{tab:CaF_directions}
\end{table}

In \refcite{graes24}, spinDMFT has already been applied to CaF$_2$ and it was shown that the experimental FID is captured very well for short times. However, up to this point, it has not been possible to access the spin dynamics over long distances and times efficiently and reliably using spinDMFT. The calculation of the FID was already computationally moderately expensive (about a few thousand core hours), and the simulation results overestimated the oscillations of the FID at larger times. For this reason, the computation of spin-diffusion constants has not been attempted. In the following, we show that the formalism presented here overcomes these limitations. We will consider the FID and the spin diffusion constants and compare the results to experimental and theoretical data. Note that we cannot perform a benchmark against Dyn-HTE, since the latter has not been extended to the XXZ model yet.

Due to the anisotropy of the Hamiltonian, the longitudinal spin direction, $z$, is distinguished from the perpendicular ones, $\perp \equiv x,y$. Hence, we need to treat these two directions separately. In addition, only the $z$ component of the total spin is conserved, while the perpendicular $x$ and $y$ components are not. Apart from these two aspects, the procedure is essentially the same as outlined in the previous sections. SpinDMFT provides us with a spin autocorrelation for both directions, which we denote by $g^{\perp}_{ii}(t)\coloneqq g^{xx}_{ii}(t) = g^{yy}_{ii}(t)$ and $g^{z}_{ii}(t) \coloneqq g^{zz}_{ii}(t)$. The autocorrelations are Fourier transformed to obtain the local resolvents $f_{ii}^{\perp}(\omega)$ and $f_{ii}^{z}(\omega)$. Using the Mori-Zwanzig formalism, we derive a separate continued fraction for the two cases. This is fully analogous to the algorithm introduced so far for the Heisenberg model. The coefficient ratios for the first order are given by
\begin{subequations}
\begin{align}
    R^{\perp,(1)}_{\vck} &= \JQ^2 N^{(0)} \left( 5 + 4 \gamma_{\vck} \right),\\
    R^{z,(1)}_{\vck} &= \JQ^2 N^{(0)} \left( 2 - 2 \gamma_{\vck} \right),\\
    \gamma_{\vck} &\coloneqq \frac1{\JQ^2} \sum_{j} \cos\left(\vck\cdot \vec{r}_{ij}\right) d_{ij}^2.
\end{align}
\end{subequations}
It should be noted that, as in the Heisenberg model, $R^{z,(1)}_{\vck}$ is zero for $\vck=\vec{0}$, which reflects the conservation of the $z$ magnetization. For $R^{\perp,(1)}_{\vck}$ this is clearly not the case because initial transverse magnetization corresponding to the FID decays quickly to zero. We point out that, therefore, only for the longitudinal self-energy in the $z$ direction a notch artifact needs to be removed while the transverse self-energy can be taken as is. Higher-order coefficient ratios are provided in a repository upon publication.
%%%%%%%%%%%%%%%%%%%%%%%%%%%%%%%%%%%%%%%%%%%%%%%%%%%%%%%%%%%%%%%%%%%%%%%%%%%%%%%%%%%%%%%%%%%%%%%%%%%%%%%%%%%%%%%%%%%%%%%%%%%%%%%%%
%\blue{REPOSITORY.}
%%%%%%%%%%%%%%%%%%%%%%%%%%%%%%%%%%%%%%%%%%%%%%%%%%%%%%%%%%%%%%%%%%%%%%%%%%%%%%%%%%%%%%%%%%%%%%%%%%%%%%%%%%%%%%%%%%%%%%%%%%%%%%%%%

To evaluate momentum sums numerically, we define a finite lattice with periodic boundary conditions considering $L=50$ sites per direction, so that the total number of sites is given by $N=L^D$. For the longitudinal case, the momentum grids are constructed equidistantly with a shift $\Delta\vck = \pi/(2La)$ in all directions analogous to the Heisenberg model. For the transverse case, the point $\vck=0$ is not numerically problematic and
we do not shift the grid for this case. We always check that the momentum grid is sufficiently fine 
to retrieve the thermodynamic limit. 

Since the range of the dipolar interaction is infinite, one would need to take all possible pair couplings on the finite lattice into account. This makes the evaluation of the sums over the couplings numerically expensive, 
especially for $n\geq 3$. But the fast $1/r^3$-decay of the couplings justifies truncating the sum to the strongest couplings. First, we compute $\JQ$ to high precision on a very large lattice. Second, we define a relative truncation parameter, here $\epsilon=\num{1e-3}$. We order the squared couplings of a spin to the rest of the lattice by their magnitude 
and successively add them up to $J_{\text{Q,trunc}}^2$. Couplings of equal magnitude should always be added as a group in order to preserve the symmetry. This procedure is stopped as soon as
\begin{align}
    \frac{\JQ-J_{\text{Q,trunc}}}{\JQ} &< \epsilon.
\end{align}
These couplings are considered strong and relevant and are thus included in the sums. The results of this truncation are summarized in \cref{tab:CaF_directions}. For the self-energies and the resulting FID below, we have checked that the effect of the truncation is smaller than the line width in the plots.

\begin{figure*}[ht]
    \centering
    \includegraphics[width=\textwidth]{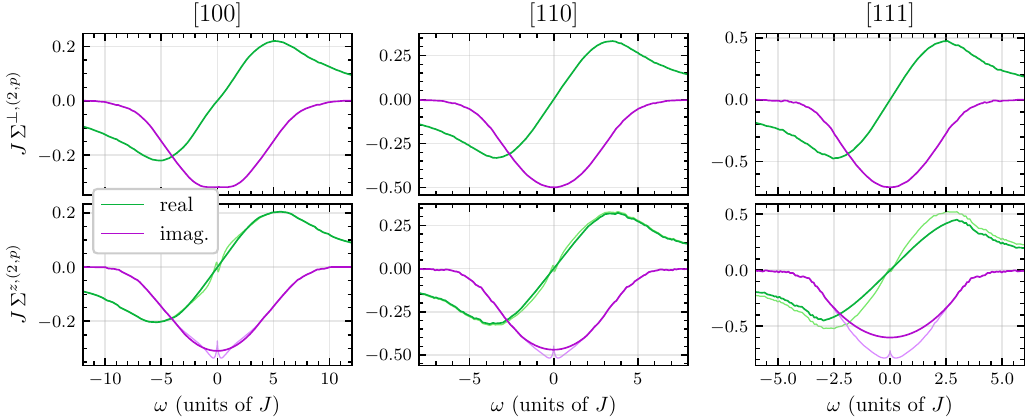}
    \caption{Self-energies obtained for CaF$_2$ considering $n=2$ for the magnetic-field directions $[100]$ with $p=7$, $[110]$ with $p=5$ and $[111]$ with $p=3$. Different columns correspond to different directions of the magnetic field with respect to the crystal axes. The upper panels show the result for the transverse  spin direction for which no extrapolation is required. The lower panels show the result for the longitudinal $z$ direction, for which the self-energy is extrapolated to 
    $\omega=0$. 
    The bare and extrapolated data are distinguished by light-colored and solid lines, respectively.}
    \label{fig:CaF_selfenergies}
\end{figure*}

For the longitudinal and transverse spin directions, we optimize the local self-energy such that the continued fraction reproduces the local resolvent. Exemplarily, we show the self-energies with $n=2$ and $p=7,5,3$ for the different magnetic-field directions in \cref{fig:CaF_selfenergies}. The overall shape of the self-energies is similar to the result obtained for the Heisenberg model. However, an important difference is that the transverse self-energy $\Sigma^{\perp}$ does not show an artifact at $\omega=0$ because the transverse spin polarization is not conserved. Hence, no diffusion occurs with respect to this spin component. As a consequence, the transverse autocorrelations decay faster than any power law, allowing spinDMFT to capture the tails much better. We conclude that no extrapolation to $\omega=0$ is necessary. The convergence with respect to $p$ is very good for $n=2$, so this order is used for the analysis of the FID below.

\begin{figure*}[ht]
    \centering
    \includegraphics[width=\textwidth]{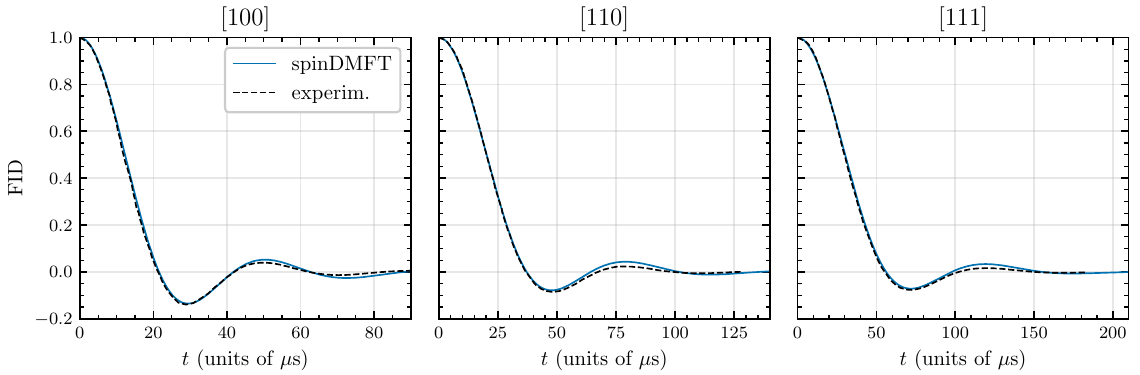}
    \caption{Normalized FIDs in CaF$_2$ for termination order $n=2$ and cluster sizes $p=7,5,3$ for the magnetic-field directions
    [100], [110], and [111], respectively. The experimental data are shown by the black dashed line and are taken from \refcite{engel74}.}
    \label{fig:CaF_FIDs}
\end{figure*}

The FIDs for all three field directions have been measured in \refcite{engel74} with high precision. The FID can generally be expressed as a sum of the normalized transverse spin correlation functions. By means of the spatial Fourier transform, it is straightforward to show
\begin{subequations}
\begin{align}
    M(t) &= \frac{4}{N} \sum_{i,j} g_{ij}^{xx}(t) = 4 \sum_{j} g_{ij}^{xx}(t) \\
    &= \frac{4}{N} \sum_{j,\vck} \mathrm{e}^{\im \vck (\vec r_j -\vec r_i)}g_{\vck}^{xx}(t) = 4 g^{xx}_{\vck=\vec{0}}(t),
\end{align}
\end{subequations}
where we assumed $S=\frac12$ and employed translational invariance. In conclusion, the FID can be computed by evaluating the transverse resolvent at zero momentum and Fourier transforming it back to the time domain. The results of this are shown in \cref{fig:CaF_FIDs} for $n=2$ together with the experimental data from \refcite{engel74}. The agreement between theory and experiment is remarkably good for all field directions. For the $[100]$ direction, almost no deviations are discernible over the whole range of time. For the $[110]$  and $[111]$ direction, the amplitude of the experimental oscillation is slightly overestimated. We attribute this to the smaller cluster sizes used for these field directions. Yet, the results are considerably closer to the experimental data than the simulation results generated solely by nl-spinDMFT previously, see \refcite{graes24}. This supports the extended approach using the Mori-Zwanzig formalism once again.

In contrast to the transverse self-energy, the longitudinal one needs to be extrapolated to $\omega=0$ as in the Heisenberg model. The corresponding bare and smoothed results are shown in \cref{fig:CaF_selfenergies} as light-colored and solid lines, respectively. For the shown order $n$ and input cluster size $p$, the area law is already fulfilled quite well for the bare data, so the extrapolation does not significantly change the self-energy. An exception to this is the $[111]$-direction, where the area is off by about \SI{18}{\percent}, so that the extrapolation cuts of a significant part of the peak. We attribute this to the fact that the 12 spins most strongly coupled to the central spin outside the cluster have coupling strengths comparable to those of the two spins already included in the cluster. These 12 spins are therefore also important, but including them would be computationally too expensive. Aside from this, we also want to mention that the convergence of the longitudinal self-energies with respect to $p$ is worse and, thus, less conclusive than for the transverse direction. Having in mind that $n=2$ worked best for all other examples in the manuscript, we cautiously use this order in the sequel.

The longitudinal diffusion constant $\mathcal{D}_{\parallel}$ in CaF$_2$ has been directly measured experimentally in \refcite{zhang98} for the $[100]$ and $[111]$ directions of the magnetic field. We access $\mathcal{D}_{\parallel}$ by computing the spin conductivity and taking the limits
\begin{align}
    \mathcal{D}_{\parallel}&= \lim_{\omega\to 0} \frac{\sigma_{\parallel}(\omega)}{\chi} = \lim_{\omega\to 0}  \lim_{k \to 0} \frac{\sigma_{\vck=k \vec{n}_B}(\omega)}{\chi}.
\end{align}
Analogous to the Heisenberg model, we derive an analytical formula for this in terms of the self-energy, see \cref{eqn:DiffConst2}. The coefficients 
\begin{align}
    c^{\parallel}_n &\coloneqq \frac{1}{J^{2n}a^2} \lim_{k\to 0} \frac{N^{z,(n)}_{\vck=k\nB}}{k^2}
    \label{eqn:coeffs_c_dipolar}
\end{align}
involve large nested coupling sums that need to be evaluated numerically on a finite grid. In principle, this can be done analogously to the evaluation of the coefficient ratios for the self-energy using truncated couplings. However, it should be noted that for $\vck=\vec 0$ the convergence with respect to the truncation parameter is very slow. Consider, for example, the first order
\begin{align}
    c^{\parallel}_1 &= \left(\frac{N^{(0)}}{Ja}\right)^2 \sum_j \left(\nB \cdot \vec{ r}_{ij}\right)^2 d_{ij}^2.
\end{align}
The summed variable decreases like $1/r^4$ with the distance $r$, but considering that the number of spins on a sphere grows like $r^2$, this translates into an effective decrease according to $1/r^2$ only. This entails that the error from considering a finite truncation radius decreases only as $1/r$. This observation can be understood physically.

%The evaluation of the self-energy involves large momentum sums for which the point $\vck=\vec 0$ turns out to be unimportant, as we confirm numerically by varying the tolerance parameter $\epsilon$ for the truncation of $\JQ$. However, for $c^{\parallel}_n$, we specifically consider the limit $\vck\to\vec 0$ and, thus, need to  the convergence. 

The local spin dynamics, realized, for example, in the autocorrelation or the FID, depend on the local dipolar field, the magnitude of which is given by the quadratic coupling constant $\JQ$. Due to the fast $1/r^3$ decay of the dipolar interaction, $\JQ^2$ converges indeed very quickly with the truncation radius, and only a few tens to a few hundreds of spins play a notable role. For spin diffusion, however, the range of the interaction is much more important. Simply put, a flip-flop process between far-away spins may be unlikely, but if it occurs, polarization has traveled a large distance. Consequently, long-range processes contribute more to the diffusion constant than one would expect naively. Roughly speaking, achieving a truncation error of less than $\SI{1}{\percent}$ in the diffusion constant requires one to take about a hundred spins per direction, i.e., about $\num{1e6}$ spins in total, into account.

\begin{figure*}[ht]
    \centering
    \includegraphics[width=\textwidth]{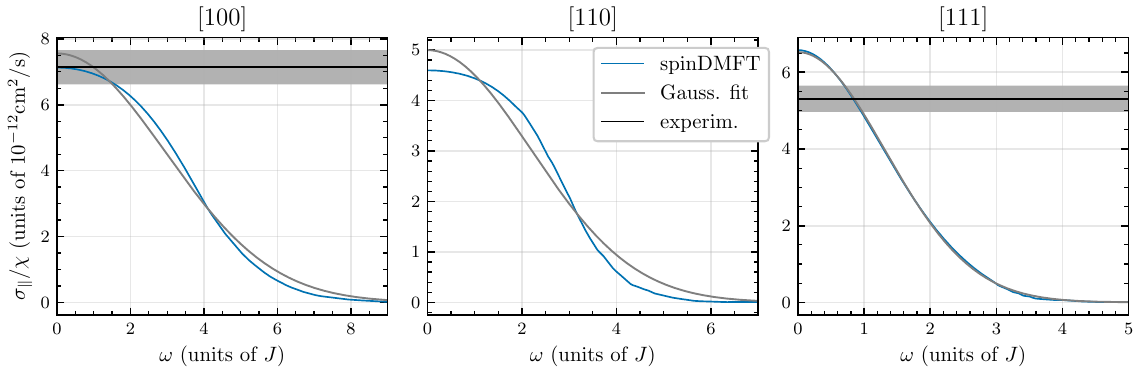}
    \caption{Spin conductivities in CaF$_2$ considering $n=2$ for the magnetic-field directions $[100]$ with $p=7$, $[110]$ with $p=5$ and $[111]$ with $p=3$. The blue lines are the numeric results and the gray lines are Gaussian fits. The black lines represent the diffusion constants obtained experimentally in \refcite{zhang98}. The gray area indicates the experimental error.}
    \label{fig:CaF_conductivities}
\end{figure*}

To speed up the computation of $c^{\parallel}_n$ for such large system sizes, we consider a set of small system sizes and extrapolate to $R\to\infty$ using the fitting formula
\begin{align}
    c(R) = c_{\infty} - \frac{\alpha}{R}.
    \label{eqn:extrap_Rinfty}
\end{align}
The results of this are tabulated in \cref{tab:dipolar_diffconst_coeff}. The resulting zero-momentum spin conductivities are displayed in \cref{fig:CaF_conductivities} versus the frequency for $n=2$. 

Analogous to the Heisenberg model, we obtain approximately Gaussian shapes for the spin conductivities. This can be well seen on the orange dashed lines representing Gaussian fits. We stress that this is an unbiased computational result, not an assumption. The diffusion constant can be read off at $\omega=0$. The experimentally measured diffusion constant is indicated by the black line. Note that for the second direction $[110]$, no experimental data are available from \refcite{zhang98}, so there is no black line. The numeric values of the diffusion constant can be read off \cref{tab:CaF_diffconsts}. The agreement between spinDMFT and experiment is excellent for the $[100]$-direction. For the $[111]$-direction, spinDMFT overestimates the experimental result by about $\SI{20}{\percent}$. The origin of this deviation is not entirely clear. On the one hand, we note that the employed cluster size in spinDMFT is the smallest for this field direction, which could explain the deviations to some extent. We also remind the reader that the self-energy of this direction was changed significantly by the extrapolation to $\omega=0$. On the other hand, it is not clear how adequate the provided error bars of the experimental diffusion constants are. For example, the diffusion constants reported by another experimental study \cite{bouti04}, see also \cref{tab:CaF_diffconsts}, are notably smaller in both considered directions. There can be various reasons for this. Very generally, it is conceivable that a tiny magnetic-field gradient in the experiment suppresses long-range flip-flop processes and thereby reduces the speed of diffusion. This would be most relevant for the $[111]$-direction, for which the coupling sums converge the slowest, i.e., for which long-range processes matter the most.

\begin{table}[h]
    \centering
    \begin{tabular}{|l|ccc|}
    \hline
    Method & $[100]$ & $[110]$ & $[111]$ \\
    \hline
    Experim. - \refcite{zhang98} & $7.1(5)$ & -- & $5.3(3)$ \\
    Experim. - \refcite{bouti04} & $6.4(9)$ & -- & $4.4(5)$ \\
    \hline
    Theo. - spinDMFT & $7.1$ & $4.6$ & $6.6$ \\
    \hline
    Theo. - \refcite{lowe67},\cite{redfi68} & $9.6$ & $6.8$ & $8.1$ \\
    Theo. - \refcite{borck68} & $7.6$ & $6.0$ & $7.2$ \\
    Theo. - \refcite{tang92} & $7.4$ & -- & -- \\
    \hline
    \end{tabular}
    \caption{Resulting diffusion constants in CaF$_2$ for different field directions $[hkl]$ in units of $10^{-12}$\si{\centi\meter\squared\per\second}. The spinDMFT results were produced considering  $n=2$ and cluster sizes $p=7,5,3$ for the respective magnetic-field direction. The theory results according to Refs.~\cite{lowe67}, \cite{redfi68} and \cite{borck68} were recreated by evaluating the coupling sums on a finite lattice cutout and extrapolating to $N\to\infty$ as described in the main text.}
    \label{tab:CaF_diffconsts}
\end{table}

In \cref{tab:CaF_diffconsts}, we additionally provide the results of a few other theoretical approaches. In 1968, Redfield and Yu \cite{redfi68} derived a coupling sum for the diffusion constant based on a moment calculation. They obtained the same result as Lowe and Gade one year earlier \cite{lowe67}, who considered a perturbative expansion of the density matrix. Around the same time, Borckmans and Walgraef \cite{borck68} derived a slightly different coupling sum based on an irreversible statistical mechanics approach. We considered the coupling sum in Eq. (35) in \refcite{redfi68} and Eq. (3.8) in \refcite{borck68}, evaluated them for varying lattice sizes, and extrapolated the result to $N\to\infty$ according to \cref{eqn:extrap_Rinfty} \footnote{We note that the resulting values of the diffusion constants in the cited references and other literature are different from the values we provide due to the use of additional approximations and/or the consideration of too small lattice sizes.}. In addition, we list the result obtained by a classical spin simulation performed by Tang and Waugh \cite{tang92}. All approaches yield diffusion constants in the same order of magnitude as the experiment, but the quantitative discrepancies are notable. We note also that the experimental diffusion constants are overestimated by all theoretical results. This supports the idea that spin diffusion in experiment could be slowed down by additional small field gradients. Aside from spinDMFT, the best agreement is obtained by the classical simulation. However, unfortunately, we can only compare the $[100]$-direction for this case as the result for the $[111]$-direction is not provided in \refcite{tang92}. We conclude that the result by spinDMFT and Mori-Zwanzig is closest to the experimental data, which supports the presented approach once more. Yet, the uncertainty in the experimental data does not allow for final statements about the accuracy.

\section{Conclusion}
\label{sec:conclusion}

The accurate description of the propagation of correlations represents a challenging task in many-body physics,
in particular over long times and large distances. If such a description is available  a large number of 
experiments can be interpreted not only qualitatively but also quantitatively. Prominent examples include
spectroscopic experiments and transport measurements. Many numerical approaches to such problems become very tedious
beyond one dimension; for a non-exhaustive list see the Introduction.

For spin systems at infinite temperature, spinDMFT represents a very efficient approach yielding
quantitative results for local quantities in two and higher dimensions. As all mean-field approaches it becomes
exact in the limit of infinite dimension or coordination number. Based on the established and successful
fermionic DMFT the question posed itself whether non-local quantities can be accessed via a local self-energy \cite{mulle89a,georg96}.

For spin systems, a fully developed diagrammatic approach has not yet been established, but power counting based on the formalism
introduced in Ref.\ \cite{schne24} indicates that the $n=1$ self-energy indeed becomes local for $D\to\infty$. But this has not yet been exploited to derive a dynamic mean-field approach and neither detours over bosonic representations of spins \cite{otsuk13} have led to performant approaches nor equations of motion in terms of spins \cite{klein95}.

Here we show that the Mori-Zwanzig formalism can be successfully combined with the spinDMFT approach.
This formalism introduces memory functions that effectively act like self-energies. This can be done
at different levels of a continued fraction which we labeled order $n$. Higher values of $n$ use more specific
properties of the underlying geometry of the spin system, but the required coefficients are more difficult
to determine. We provided evidence that the self-energies for increasing order become
local very quickly for dimensions beyond one. This allowed us to determine the self-energies from the result of 
the local autocorrelation obtained by spinDMFT or nl-spinDMFT.
Once the self-energy is determined, the whole range of correlations is accessible for any time and any
spatial distance. This enabled us to compute dynamic structure factors, dynamic spin conductivities,
and spin diffusion constants as well as free-induction decays. 

These calculations can be performed very efficiently. Using single-site spinDMFT to determine the 
input autocorrelation, only a few core minutes are required, while cluster calculations for $p>1$ require a few tens of core hours but can be  perfectly parallelized. Moreover, the approach is highly flexible.
We illustrated this by its application to an anisotropic spin model with long-range dipolar
interactions. This distinguishes the proposed approach from purely numerical approaches
such as tensor network approaches \cite{vlaar21,anand26}.

Compared to the established fermionic DMFT, on the one hand, the proposed approach is formulated so far only for
infinite temperatures, which is a limitation. 
But first steps to extend it to finite temperature have been proposed \cite{bieni26}.
On the other hand, the successive inclusion of information on the finite dimensional lattice
for increasing order of the Mori-Zwanzig formalism allowed us to capture dynamic correlations for 
finite dimensional systems quantitatively. This goes beyond what is achieved in fermionic
DMFT. The correct temporal power-law tails of the autocorrelations in two and three dimensions
nicely illustrate this point. 

The flexibility of the approach renders it possible to apply it to a multitude of systems
with complicated, less symmetric couplings including long-range interactions. An extension
to systems without translational invariance can be envisaged as well. Then the Mori-Zwanzig formalism
must be used in its matrix form of which the first steps have been included here. This is particularly relevant in the context of dynamic nuclear polarization, where spin diffusion is inhomogeneous due to the presence of unpaired electrons \cite{chess23}. Further methodological objectives comprise to treat systems at finite temperatures
and to avoid the smoothing of the self-energies for conserved quantities altogether.
Finally, non-equilibrium settings where the system is driven by a certain pulse protocol
to realize tailored non-equilibrium states are within the scope of future extensions as well.
Thus, the presented algorithm paves the way for many intriguing future developments.

\section{Acknowledgments}

We are grateful to Erik Fitzner and Björn Sbierski from the University of Tübingen for providing the benchmark data obtained by Dyn-HTE and for insightful discussions. We also thank Joachim Stolze, Pranay Venkatesh, Przemys\l{}aw Bieniek, and  Antonia Jo\"elle Bock for useful discussions. TG acknowledges funding by the ETH postdoctoral fellowship programme. 

\FloatBarrier

\crefalias{section}{appendix}
\crefalias{subsection}{subappendix}
\appendix

\section{Derivation of the continued fraction in the Mori-Zwanzig formalism}
\label{app:morizwanzig}

This appendix includes a brief derivation of the projection operator formalism and a presentation of
how it can be used to derive a continued fraction. More comprehensive presentation  can be found for example in Refs.~\cite{Forster75,fulde95}. 

We consider the general resolvent 
\begin{align}
    f_{ij}(\omega) &= \opscalar{\oA_i}{\frac1{\omega-\Liouv}\oA_j}
\end{align}
with an arbitrary operator basis $\{\op{A}_i\}$ and Liouvillian $\mathcal{L}$, i.e., the commutation with
a Hamiltonian. We define the projection superoperator 
\begin{subequations}
\begin{align}
    \mathcal{P} &\coloneqq \sum_{ij} \left(\dul{N}^{-1}\right)_{ij} \left\vert \oA_{i} \right)\left( \oA_{j} \right\vert,
    \\
    N_{ij} &\coloneqq \opscalar{\oA_i}{\oA_j}
\end{align}
\end{subequations}
and its orthogonal complement
\begin{align}
    \mathcal{Q} &\coloneqq 1-\mathcal{P}.
\end{align}

Using the algebraic operator identity 
\begin{align}
    \frac1{\op{X}-\op{Y}} &= \frac1{\op{X}} + \frac1{\op{X}} \op{Y} \frac1{\op{X}-\op{Y}},
\end{align}
it is straightforward to show
\begin{subequations}
\begin{align}
    f_{ij}(\omega) &= \opscalar{\oA_i}{\frac1{\omega-\Liouv\mathcal{Q}-\Liouv\mathcal{P}}\oA_j} \\
    &= \opscalar{\oA_i}{\left[\frac1{\omega-\Liouv\mathcal{Q}} + \frac1{\omega-\Liouv\mathcal{Q}}\Liouv \mathcal{P} \frac1{\omega - \Liouv}\right]\oA_j}.
    \label{eqn:mz_both_terms}
\end{align}
\end{subequations}
The first fraction can be expanded in  $1/\omega$. Since $\mathcal{Q}$ projects on the orthogonal complement of operator space
of $\{\op{A}_i\}$, only the first order contributes and we obtain
\begin{align}
    \opscalar{\oA_i}{\frac1{\omega-\Liouv\mathcal{Q}}\oA_j} &= \opscalar{\oA_i}{\frac1{\omega}\oA_j} = \frac{N_{ij}}{\omega}.
    \label{eqn:mz_1st_term}
\end{align}
For the second term, we insert the definition of the projection operator yielding
\begin{subequations}    
\begin{align}
    &\opscalar{\oA_i}{\frac1{\omega-\Liouv\mathcal{Q}}\Liouv \mathcal{P} \frac1{\omega - \Liouv}\oA_j} \\
    &= \sum_{mn} \opscalar{\oA_i}{\frac1{\omega-\Liouv\mathcal{Q}}\Liouv \oA_m}\left(\dul{N}^{-1}\right)_{mn} \opscalar{\oA_n}{ \frac1{\omega - \Liouv}\oA_j} \\
    &= \frac1{\omega} \left( \dul{K} \, \dul{N}^{-1} \dul{f}(\omega) \right)_{ij},
    \label{eqn:mz_2nd_term}
\end{align}
\end{subequations}
where we defined
\begin{subequations}
\begin{align}
    K_{ij}(\omega) &\coloneqq \opscalar{\oA_i}{\frac{\omega}{\omega-\Liouv\mathcal{Q}}\Liouv \oA_j} = \Omega_{ij} + M_{ij}(\omega) \\
    \Omega_{ij} &\coloneqq \opscalar{\oA_i}{\Liouv \oA_j} \\
    M_{ij}(\omega) &\coloneqq \opscalar{\oA_i}{\Liouv\mathcal{Q}\frac{1}{\omega-\Liouv\mathcal{Q}}\Liouv \oA_j}.
\end{align}
\end{subequations}

Inserting \cref{eqn:mz_1st_term} and \cref{eqn:mz_2nd_term} into \cref{eqn:mz_both_terms} 
and solving for the resolvent yields
\begin{subequations}
\begin{align}
    \dul{f}(\omega) &= \frac1{\omega - \dul{K}(\omega) \, \dul{N}^{-1}} \dul{N} 
    \\
    &= \frac1{\omega - \dul{\Omega} \, \dul{N}^{-1} -\dul{M}(\omega) \, \dul{N}^{-1}} \dul{N}.
\end{align}
\end{subequations}
The matrix $\dul{\Omega}$ corresponds to a static offset and does not occur for the cases in this article 
as we will point out below. The second matrix $\dul{M}(\omega)$ is what we call \emph{memory function}. It can be rewritten in a symmetric manner 
\begin{subequations}
\begin{align}
    M_{ij}(\omega) &= \opscalar{\oA_i}{\Liouv\mathcal{Q}\frac{1}{\omega-\mathcal{Q}\Liouv\mathcal{Q}} \mathcal{Q}\Liouv \oA_j}.
\end{align}
\end{subequations}
This expression is of the same form as the definition of $f_{ij}(\omega)$.
This is obvious if we replace $\op{A}_i$ by $\op{A}'_i \coloneqq \mathcal{Q} \Liouv \op{A}_i$ and 
$\Liouv$ by $\Liouv'\coloneqq \mathcal{Q}\Liouv\mathcal{Q}$. Thus, we can apply the exactly same procedure again 
replacing $\op{A}_i$ by $\op{A}'_i$ and $\Liouv$ by $\Liouv'$ in all formulas. 
This leads to the next projection superoperators $\mathcal{P}'$ and $\mathcal{Q}'$, 
next coefficients $N'_{ij}$ and $\Omega'_{ij}$ and a next memory function $M_{ij}'(\omega)$. 
By iterating this procedure one can express the resolvent as a continued fraction
\begin{subequations}
\begin{align}
    \dul{f}(\omega) &= \dul{M}^{(0)}(\omega), \\
    \dul{M}^{(n)}(\omega) &= \frac{1}{\omega - \dul{M}^{(n+1)}(\omega) \left(\dul{N}^{(n)}\right)^{-1}}\, \dul{N}^{(n)}, \quad  \text{for} \ n\geq 0. 
\end{align}
\end{subequations}
The coefficient matrices are given by
\begin{align}
    N^{(n)}_{ij} &\coloneqq
    \opscalar{\oA_i^{(n)}}{\oA_j^{(n)}},
\end{align}
where we defined
\begin{subequations}
\begin{align}
    \oA_{i}^{(0)} &\coloneqq \oA_i, &
    \oA_{i}^{(n)} &\coloneqq\left(\prod_{q=n}^{1}\mathcal{Q}^{(q)}\Liouv^{(q)}\right)\oA_i, \\
    \Liouv^{(1)} &\coloneqq \Liouv, & 
    \Liouv^{(q)} &\coloneqq \left(\prod_{p=q-1}^{1}\mathcal{Q}^{(p)}\right)\Liouv\left(\prod_{p=1}^{q-1}\mathcal{Q}^{(p)}\right), 
\end{align}
\end{subequations}
with $n \geq 1$ and $q\geq 2$, and the general projection superoperators 
\begin{subequations}
\begin{align}
    \mathcal{P}^{(p)} &\coloneqq \sum_{ij} \left(\dul{N}^{(p-1)}\right)^{-1}_{ij} \left\vert \oA_{i}^{(p-1)} \right)\left( \oA_{j}^{(p-1)} \right\vert, \\ \mathcal{Q}^{(p)} &\coloneqq 1-\mathcal{P}^{(p)},
\end{align}
\end{subequations}
with $p \geq 1$. The static offset is given by
\begin{align}
    \Omega^{(n)}_{ij} &\coloneqq \opscalar{\oA_i^{(n)}}{\Liouv^{(n+1)} \oA_j^{(n)}}.
    \label{eqn:offset}
\end{align}

In this article, we consider the original operator basis $\{\op{A}_i\} = \{\Sa_i\}$. We define that these operators are odd under spin inversion because they contain a product of an odd number of spin operators. For a bilinear Hamiltonian and $S=\frac12$, it is shown that the action of the Liouvillian changes the number of spin operators in a product exactly by $\pm 1$, see Ref.~\cite{graes21}, Eqs. (A14a-c); this means that the parity changes from odd to even or vice versa. This implies that in \cref{eqn:offset}, the parity of the left part of the scalar product is always different from the parity of the right part. Thus, $\Omega^{(n)}_{ij}$ vanishes for all cases considered here and we can replace $K$ by $M$. We stress that the situation changes for $S>\frac12$ and/or if the Hamiltonian contains linear spin terms.

To be explicit, we provide the expressions for the first four coefficients
\begin{widetext}
\begin{subequations}
\label{eqn:Nn_explicitly}
\begin{align}
    N^{(0)}_{ij} &= \opscalar{\Sa_i}{\Sa_j},\\
    N^{(1)}_{ij} &= \opscalar{\mathcal{Q}^{(1)}\Liouv\Sa_i}{\mathcal{Q}^{(1)}\Liouv\Sa_j},\\
    N^{(2)}_{ij} &= \opscalar{\mathcal{Q}^{(2)}\mathcal{Q}^{(1)}\Liouv\mathcal{Q}^{(1)}\Liouv\Sa_i}{\mathcal{Q}^{(2)}\mathcal{Q}^{(1)}\Liouv\mathcal{Q}^{(1)}\Liouv\Sa_j}, \\
    N^{(3)}_{ij} &= \opscalar{\mathcal{Q}^{(3)}\mathcal{Q}^{(2)}\mathcal{Q}^{(1)}\Liouv\mathcal{Q}^{(1)}\mathcal{Q}^{(2)}\mathcal{Q}^{(1)}\Liouv\mathcal{Q}^{(1)}\Liouv\Sa_i}{\mathcal{Q}^{(3)}\mathcal{Q}^{(2)}\mathcal{Q}^{(1)}\Liouv\mathcal{Q}^{(1)}\mathcal{Q}^{(2)}\mathcal{Q}^{(1)}\Liouv\mathcal{Q}^{(1)}\Liouv\Sa_j},
    \label{eqn:N3ijgeneral}
\end{align}
\end{subequations}
\end{widetext}
where we used that $\mathcal{Q}^2=\mathcal{Q}$ as for any projection operator.

\section{Calculation of the coefficients}
\label{app:coefficients}

To compute the continued fraction in \cref{eqn:contfracmomentum} up to a certain order $n$, 
the coefficients $N^{(q)}_{\vck}$ with $q\leq n$ are required. They are calculated in real space through 
\cref{eqn:Nn_explicitly} and carried over to momentum space by \cref{eqn:coefficients_momentum_space}. 
We consider a hypercubic lattice with nearest neighbor interactions and $S=\frac12$. 

The first coefficient is 
\begin{align}
    N^{(0)}_{\vck} &= N^{(0)} = \frac14 %\frac{S(S+1)}{3}
\end{align}
independent of the underlying geometry. The computation of the second coefficient is also straightforward. We recall that for 
a bilinear Hamiltonian and spin $S=1/2$ the Liouvillian changes the number of spin operators in a product exactly by $\pm 1$. 
This allows us to neglect some of the occurring projection operators depending on whether the number of Liouvillians 
on the left and on the right hand side is even or odd. 

For the second coefficient, we can omit $\mathcal{Q}^{(1)}$ and obtain
\begin{subequations}
\begin{align}
    N^{(1)}_{\vck} &= \opscalar{\Liouv\Sa_{\vck}}{\Liouv\Sa_{\vck}} 
    \\
    & = 2 \left(N^{(0)}\right)^2 \JQ^2 \left(1-\gamma_{\vck}\right) 
\end{align}
\end{subequations}
where $\JQ$ is the quadratic coupling sum, see \cref{eqn:quadcouplingsum}, and 
\begin{subequations}
\begin{align}
   \gamma_{\vck} &\coloneqq \frac1{\JQ^2} \sum_{j} e^{-\im \vck (\vcr_j-\vcr_i)} J_{ij}^2
   \\
   &= \frac{1}{D} \sum_{\alpha} \cos (k_{\alpha} a).
\end{align}
\end{subequations}

For the third coefficient, we need to take into account the action of the first projection $\mathcal{Q}^{(1)}$ (counted from left to right)
\begin{subequations}    
\begin{align}
    & N^{(2)}_{\vck} = \opscalar{\Liouv^2\Sa_{\vck}}{\mathcal{Q}^{(1)}\Liouv^2\Sa_{\vck}} \\
    &= \opscalar{\Liouv^2\Sa_{\vck}}{\Liouv^2\Sa_{\vck}} - \frac1{N^{(0)}}\sum_{\vck'} \opscalar{\Liouv^2\Sa_{\vck}}{\Sa_{\vck'}}\opscalar{\Sa_{\vck'}}{\Liouv^2\Sa_{\vck}} \\
    %&= \opscalar{\Liouv^2\Sa_{\vck}}{\Liouv^2\Sa_{\vck}} - \frac1{N^{(0)}}\sum_{\vck'} \opscalar{\Liouv\Sa_{\vck}}{\Liouv\Sa_{\vck'}}^2 \\
    &= C^{(2)}_{\vck} - \frac{1}{N^{(0)}} \left(N^{(1)}_{\vck}\right)^2.
\end{align}
\end{subequations}
The evaluation of the first term 
\begin{align}
    C^{(2)}_{\vck} &\coloneqq \opscalar{\Liouv^2\Sa_{\vck}}{\Liouv^2\Sa_{\vck}}
\end{align}
is rather involved so that we perform it by automated symbolic computation. 
The program finds all possible ways of combining Pauli matrices in real space under a trace 
and reduces the expression to sums of the couplings yielding
\begin{widetext}
\begin{subequations}
\begin{align}
    2^6 C^{(2)}_{ij} &= 6 \sum_{r} J_{ir}^{2} J_{jr}^{2} + \delta_{ij} \Bigl( -12 \sum_{r} J_{ir}^{4} 
    + 4 \sum_{r,s} J_{ir}^{2} J_{rs}^{2}     -4 \sum_{r,s} J_{ir} J_{is} J_{rs}^{2} 
    +2 \sum_{r,s} J_{ir}^{2} J_{is} J_{rs}  -2 \sum_{r,s} J_{ir} J_{is}^{2} J_{rs}
    \nonumber\\
    & \quad +10 \sum_{r,s} J_{ir}^{2} J_{is}^{2} \Bigr) 
    -4 \sum_{r} J_{ij}^{2} J_{ir} J_{jr} +4 \sum_{r} J_{ij} J_{ir} J_{jr}^{2}  +4 \sum_{r} J_{ij} J_{ir}^{2} J_{jr} 
    -10 \sum_{r} J_{ij}^{2} J_{jr}^{2}  +12 J_{ij}^{4} -10 \sum_{r} J_{ij}^{2} J_{ir}^{2} 
    \label{eq:first}\\
    & = 6 J_{\mathrm{C4},ij}^4 + \delta_{ij} \Bigl( -12 \JT^{4} +14 \JQ^4 -4 J_{\mathrm{M}}^4 \Bigr) 
    -4 J_{ij}^{2} J_{\mathrm{C2},ij}^2 +4 J_{ij} \left(J_{\mathrm{C3},ij}^3 +J_{\mathrm{C3},ji}^3 \right) 
    -20 J_{ij}^{2} \JQ^{2} + 12 J_{ij}^{4}.
    \label{eq:second}
\end{align}
\end{subequations}
\end{widetext}
The first expression \eqref{eq:first} is valid for any geometry. The second expression \eqref{eq:second} holds true for translationally invariant systems. For brevity, we use the definitions
\begin{subequations}
\begin{align}
    \JT^4 &\coloneqq \sum_{r} J_{ir}^4,\\
    J_{\mathrm{M}}^4 &\coloneqq \sum_{r,s} J_{ir} J_{is} J_{rs}^2, 
    \\ J_{\mathrm{C2},ij}^2 &\coloneqq \sum_{r} J_{ir} J_{jr} 
    \\ J_{\mathrm{C3},ij}^3 &\coloneqq \sum_{r} J_{ir}^2 J_{jr} 
    \\    J_{\mathrm{C4},ij}^4 &\coloneqq \sum_{r} J_{ir}^2 J_{jr}^2.
\end{align}
\end{subequations}

For a simple cubic lattice with nearest-neighbor interaction, one has $J_{ij} J_{\mathrm{C2},ij} = 0$, $J_{ij} J_{\mathrm{C3},ij} = 0$, and $J_{\mathrm{M}}=0$, because nearest neighbors do not share any neighbors. 
Furthermore, one has $\JQ^2 = 2D J^2$ and $\JT^4 = 2D J^4$, where $J$ is the nearest-neighbor coupling strength 
and $D$ the lattice dimension. The remaining terms are transformed into momentum space according to 
\begin{subequations}
\begin{align}
    \delta_{ij} &\to 1 \\
    J_{ij}^n &\to 2J^n \sum_{\alpha} \cos(k_\alpha a)\\
    J_{\mathrm{C4},ij}^4 &\to 2J^4 \sum_{\alpha\beta} \left(\cos(k_\alpha a+ k_\beta a) + \cos(k_\alpha a- k_\beta a) \right)
\end{align}
\end{subequations}
with $\alpha,\beta \in \{x,y,z\}$ and $a$ being the lattice constant. Eventually, this leads to
\begin{subequations}
\begin{align}
    \frac{2^6}{J^4} C^{(2)}_{\vck} &= \left( 80 D^2 - 24 D \right) \left(1 - \gamma_{\vck}\right) - 24D^2 (1-\rho_{\vck}) 
    \\
    \rho_{\vck} &\coloneqq \frac1{2D^2} \sum_{\alpha\beta} \cos(k_\alpha a+ k_\beta a) + \cos(k_\alpha a- k_\beta a)
\end{align}
\end{subequations}

The program is also able to compute two more orders within reasonable run time. For the third order, we consider \cref{eqn:N3ijgeneral} and again remove the projectors that are irrelevant for parity reasons yielding
\begin{align}
    N^{(3)}_{\vck} &= \opscalar{\mathcal{Q}^{(2)}\Liouv\mathcal{Q}^{(1)}\Liouv^2\Sa_{\vck}}{\mathcal{Q}^{(2)}\Liouv\mathcal{Q}^{(1)}\Liouv^2\Sa_{\vck}}.
\end{align}
Furthermore, we note that 
\begin{subequations}
\begin{align}
    \left\vert \mathcal{Q}^{(2)} \Liouv \Sa_{\vck} \right) &= \left\vert \left(1-\mathcal{P}^{(2)} \right) \Liouv \Sa_{\vck} \right)
    \\
    & = \left\vert \left(1-1 \right) \Liouv \Sa_{\vck} \right)
    \\
    & = 0.
\end{align}
\end{subequations}
This implies that inserting $1-\mathcal{P}^{(1)}$ for $\mathcal{Q}^{(1)}$, the term with the projector $\mathcal{P}^{(1)}$ will eventually be zero after the action of $\mathcal{Q}^{(2)}$. 
Hence, we can omit $\mathcal{Q}^{(1)}$ in the full expression so that we obtain
\begin{subequations}
\begin{align}
    N^{(3)}_{\vck} &= \opscalar{\Liouv^3\Sa_{\vck}}{\mathcal{Q}^{(2)}\Liouv^3\Sa_{\vck}} \\ 
    &= \opscalar{\Liouv^3\Sa_{\vck}}{\Liouv^3\Sa_{\vck}} \nonumber \\
    & \quad - \sum_{\vck'} \frac1{N_{\vck'}^{(1)}} \opscalar{\Liouv^3\Sa_{\vck}}{\mathcal{Q}^{(1)}\Liouv \Sa_{\vck'}} \opscalar{\mathcal{Q}^{(1)}\Liouv \Sa_{\vck'}}{\Liouv^3\Sa_{\vck}} \\
    &= C^{(3)}_{\vck} - \frac{1}{N_{\vck}^{(1)}} \left( C_{\vck}^{(2)} \right)^2.
\end{align}
\end{subequations}
The term 
\begin{align}
    C^{(3)}_{\vck} &\coloneqq \opscalar{\Liouv^3\Sa_{\vck}}{\Liouv^3\Sa_{\vck}}
\end{align}
is again evaluated by computer aid. It is not useful to print the resulting lengthy expressions here.
But they will be provided in a repository upon publication.

%%%%%%%%%%%%%%%%%%%%%%%%%%%%%%%%%%%%%%%%%%%%%%%%%%%%%%%%%%%%%%%%%%%%%%%%%%%%%%%%%%%%%%%%%%%%%%%%%%%%%%%%%%%%%%%%%%%%%%%%%%%%%%%%%
%\blue{REPOSITORY.}
%%%%%%%%%%%%%%%%%%%%%%%%%%%%%%%%%%%%%%%%%%%%%%%%%%%%%%%%%%%%%%%%%%%%%%%%%%%%%%%%%%%%%%%%%%%%%%%%%%%%%%%%%%%%%%%%%%%%%%%%%%%%%%%%%

\section{Numerical details of the self-energy computation}
\label{app:numerics}

In this appendix, we discuss the main steps of the numerical procedure to determine a smooth self-energy. The testing and analysis is carried out explicitly for the example of the Heisenberg model in $D=2$ and $D=3$.

\subsection{Minimization procedure, stability and numerical errors}
\label{subapp:min_and_num_err}

For the minimization of the deviation between the autocorrelation from spinDMFT and from the terminated Mori-Zwanzig resolvent $\Phi(\omega)$ (see \cref{eqn:Phi}), we use the python routine \emph{scipy.optimize.minimize} with the solver \emph{L-BFGS-B}. We set the upper bound of $\imagpart\Sigma^{(n)}(\omega)$ to zero and the lower bound to $-5/J$. Note that we vary only the imaginary part in the first place although we consider both the deviations of the real and the imaginary part to be relevant. We numerically observe that the minimization becomes less stable for large values of $\omega$, i.e., numerical or systematic errors become increasingly relevant. We discuss this in detail in the following. 

The input autocorrelation is computed on a finite spin cluster, which entails a systematic error. The latter can only be reduced by increasing the cluster size $p$. We consider the behavior of $\Sigma^{(n,p)}$ with increasing $p$ in \cref{app:convergence}.

\begin{figure*}
    \centering
    \includegraphics[width=\textwidth]{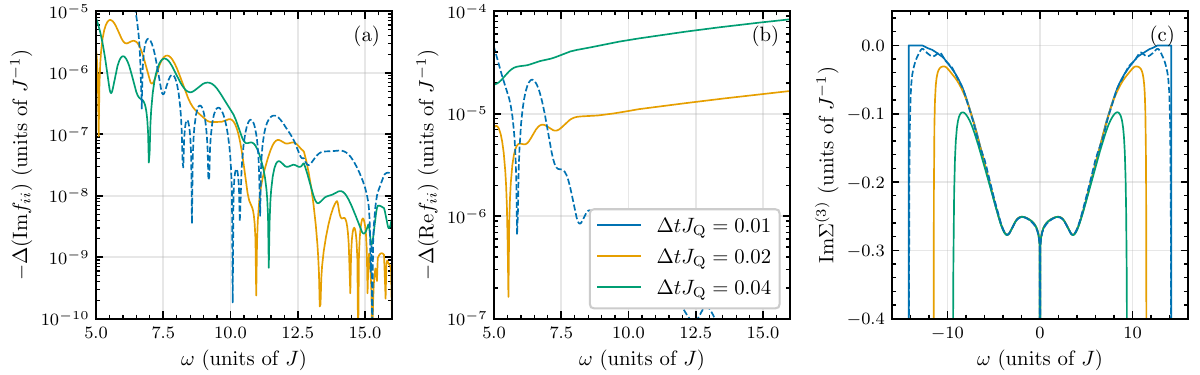}
    \caption{Analysis of the error from the finite time discretization. (a) Absolute difference between the imaginary part of the resolvent between a given discretization and the best discretization $\Delta t \JQ = 0.01$. The dashed blue line shows the deviation for $\Delta t \JQ = 0.01$ between two different sample sizes. (b) Same as (a), but for the real part of the resolvent. (c) Resulting self-energy after a single iteration step.}
    \label{fig:timedisc}
\end{figure*}

The autocorrelation is computed on a finite time grid with equidistant step size $\Delta t$. This entails a time-discretization error, the magnitude of which can be estimated by comparing the results for different $\Delta t$. As an example, we consider the Heisenberg model with $D=3$ and $p=7$ in \cref{fig:timedisc}. We recall that the spinDMFT calculation requires to average over a large number of realizations of 
time series of the random environment field experienced by a single spin. This number is the sample size and needs to be large to control
the statistical error.  Here, it is chosen to be large enough that the statistical error can be essentially neglected for the analysis. The left and middle figures show the imaginary and real parts of the error of the resolvent in logarithmic representation as solid lines. The error is estimated as the absolute difference between the corresponding data and the best available discretization $\Delta t \JQ =0.01$. Accordingly, there is no blue solid line. The right figure shows the resulting imaginary part of the self-energy after a single iteration step considering $\realpart \Sigma^{(3,7)}(\omega) = 0$ as the initial input. For all cases, the self-energy diverges at some point, but as $\Delta t$ is decreased, the frequency at which the procedure becomes unstable increases. A striking observation is that close to the frequencies of divergence, the error and the magnitude of the imaginary part of the resolvent are already very close to zero, but
showing strong relative statistical fluctuations. The self-energy does not exhibit these fluctuations, so the imaginary part is most likely not responsible for the numerical instabilities. To underline this, we also show the result for $\Delta t \JQ=0.01$ considering a sample size reduced by a factor of $20$, which should increase the statistical error in the resolvent by a factor of $\sqrt{20}$. This is shown by the dashed blue lines. Even though the deviation of the imaginary part is of the same order of magnitude as for the coarser discretizations, the self-energy diverges at the same point as for $\Delta t \JQ=0.01$ with the much larger sample size. Hence the deviations of the imaginary part of the resolvent, which are mainly of statistical origin, are not responsible for the numerical instabilities. On the other hand, the real part of the resolvent is continuously shifted by the discretization error, which can be well seen in the figure in the middle. This shift is likely the origin of the divergence of the self-energy for large $\omega$.

For the best discretization, $\Delta t \JQ=0.01$, the self-energy already dropped to numerical zero before diverging. Hence, the divergence can simply be truncated in this case. For all results shown in this manuscript, we consider a small cutoff $\epsilon = \num{1e-4}$ and set the imaginary part of the self-energy to zero once $|\imagpart \Sigma^{(n)}(\omega)|$ falls below that value for the first time for increasing $|\omega|$.

For the coarser discretizations, the frequency of divergence is smaller, so that a straightforward truncation is clearly not possible. We note that also for $\Delta t \JQ=0.01$ with reduced sample size, a truncation of $\imagpart \Sigma^{(3)}(\omega)$ is challenging because the tail is subject to relatively strong statistical fluctuations. It is thus not exactly clear, at which $|\omega|$ the truncation should be applied in this case. 

From these considerations, we conclude that the most attention should be given to the discretization error and, thus, to the choice of the step width $\Delta t$. Yet, the statistical error is not irrelevant because its size must be small enough to facilitate the truncation of the self-energy at large $|\omega|$. Even if the self-energy does not diverge at any point, we still recommend to perform the truncation because, otherwise, sum rules may be strongly violated if random fluctuations are added over a large interval. This can be a problem for the extrapolation of $\imagpart \Sigma$ to $\omega=0$ by means of the area law, which will be discussed in \cref{subapp:extrapolation}. 

The results for the Heisenberg model and for the anisotropic model shown in \cref{sec:gauging}  and \cref{sec:application}, respectively, refer to the second-order termination. Simulating the corresponding input autocorrelations to sufficient numerical precision required moderate computational effort, up to a few hundred core hours for the largest considered cluster size $p=9$. In the following appendices, we also consider the third-order termination, which requires considerably higher numerical precision and thus computational effort, reaching up to a few thousand core hours for $p=9$.

\subsection{Kramers-Kronig integration}

The principal value in the Kramers-Kronig relation can be evaluated by integrating a small region around the singularity according to
\begin{subequations}
\begin{align}
    g(\omega) &= \textbf{P}\int_{-\infty}^{\infty} \mathrm{d}\omega' \, \frac{f(\omega' )}{\omega'-\omega} 
    \\
    &= \int_{-\infty}^{\omega-\frac{\Delta\omega}{2}} \!\!\! \mathrm{d}\omega' \, \frac{f(\omega' )}{\omega'-\omega} + \int_{\omega+\frac{\Delta\omega}{2}}^{\infty} \!\!\! \mathrm{d}\omega' \, \frac{f(\omega' )}{\omega'-\omega} + P(\omega) 
    \\
    P(\omega) &= \textbf{P} \int_{\omega-\frac{\Delta\omega}{2}}^{\omega+\frac{\Delta\omega}{2}} \mathrm{d}\omega' \, \frac{f(\omega)}{\omega'-\omega}\\
    &= \int_{\omega-\frac{\Delta\omega}{2}}^{\omega+\frac{\Delta\omega}{2}}\!\!\! \mathrm{d}\omega' \, \frac{f(\omega) 
    + f'(\omega)(\omega'-\omega)+\dots}{\omega'-\omega}\\
    & = \Delta \omega f'(\omega) + \mathcal{O}(\Delta \omega^2).
\end{align}
\end{subequations}

For the numerical evaluation, we discretize the frequency into $2L+1$ intervals according to 
$\omega \in \{-L\Delta\omega, -(L-1) \Delta\omega, \dots, L\Delta \omega \}$.
The derivative is evaluated using the ratio of the differences. 
The remaining integrals are evaluated using the mid-point rule so that we compute in total
\begin{subequations}
\begin{align}
   g(\mu\Delta\omega) &\approx \sum_{j=-L}^{L} W_{\mu-\nu} \frac{f(\nu\Delta \omega)}{\nu-\mu},
   \\
   W_q &= 
   \begin{cases}
   0, & \text{if}\quad q=0,\\
   \frac32, & \text{if}\quad q=\pm1,\\
   1, & \text{else.} 
   \end{cases}
\end{align}
\end{subequations}

\subsection{Convergence criterion}

As criterion of  convergence, we use the maximum differences
\begin{subequations}
\begin{align}
    \Delta_{\realpart} &\coloneqq \frac{\max|\realpart \Sigma_{(i+1)}(\omega) - \realpart \Sigma_{(i)}(\omega)|}{\max |\realpart \Sigma_{(i+1)}(\omega)|} \\
    \Delta_{\imagpart} &\coloneqq \frac{\max|\imagpart \Sigma_{(i+1)}(\omega) - \imagpart \Sigma_{(i)}(\omega)|}{\max |\imagpart \Sigma_{(i+1)}(\omega)|}
\end{align}
\end{subequations}
between two subsequent iteration steps $(i)$ and $(i+1)$. These values are compared to a predefined threshold $\Delta_0 = \num{1e-3}$. If the difference is below the threshold, the iteration is stopped; otherwise the algorithm continues to search for the self-energy. For the examples considered in this article, practical convergence is reached within less than 15 iteration steps, 
mostly within about $i=5$ steps.

\subsection{Extrapolation of the self-energy to small frequencies}
\label{subapp:extrapolation}

As pointed out in the main text, the artifacts at $\omega=0$ in the self-energy result from the fact that spinDMFT does not account for globally conserved quantities at long time scales. Thus, the self-energies need to be extrapolated smoothly to zero frequency to capture spin diffusion correctly. This is done by a parabolic fit
\begin{align}
    \imagpart \Sigma^{(n)}(\omega) &= a \omega^2 + y_0, & \omega&\in [-\omega_{\conn}, \omega_{\conn}].
    \label{eqn:parabolic}
\end{align}
Clearly, we require three conditions to determine the parameters $a, y_0$ and $\omega_{\conn}$. One condition can be derived from an analytic expression for the area under $\imagpart \Sigma^{(n)}(\omega)$, a so-called sum rule. To derive it, we consider the exact definition of the $n$-th order self-energy
\begin{align}
    \Sigma^{(n)}_{\vck}(\omega) &= \frac1{N^{(n)}_{\vck}} \opscalar{\oA_{\vck}^{(n)}}{ \frac1{\omega -\Liouv^{(n+1)} } \oA_{\vck}^{(n)}}.
\end{align}
Integrating the fraction over the entire frequency domain, we obtain
\begin{align}
    \int_{-\infty}^{\infty}\frac1{\omega +\im 0^+ -\Liouv^{(n+1)}} \mathrm{d} \omega &=  - \pi \im.
\end{align}
This eventually yields
\begin{align}
    A &\coloneqq \int_{-\infty}^{\infty} \imagpart \Sigma^{(n)}_{\vck}(\omega) \mathrm{d} \omega = -\pi
\end{align}
for the area of $\imagpart \Sigma^{(n)}_{\vck}(\omega)$ independent of order and momentum. 

Before discussing how this can be used for smoothing the self-energy, we briefly analyze how well the sum rule is fulfilled by the bare numerical data. In \cref{tab:area_law_D=2} and \cref{tab:area_law_D=3}, we list the value of
\begin{align}
    \epsilon_{\text{bare}} &\coloneqq \left|\frac{A_{\text{num}}-A}{A}\right|,
\end{align}
i.e., the deviation of the numerical area $A_{\text{num}}$ from the analytical area $A$ for different $D$, $p$, and $n$. Two tendencies can be identified. First, $\epsilon_{\text{bare}}$ decreases for increasing $p$ except for a few minor exceptions. This is not surprising because the cluster size increases the accuracy of the input autocorrelation and thereby also of the self-energy. Second, $\epsilon_{\text{bare}}$ appears to be increasing with the order $n$. At first sight, this is surprising  because one expects the results to improve  for higher orders because more information on the geometry of the spin systems is included. Then, the exact self-energy would describe the spin dynamics more accurately.
But the numerically determined one  turns out to be more sensitive to the details of the input propagator and, thus, to its systematic  and statistical errors. A similar behavior has also been found with respect to the numerical errors in\cref{subapp:min_and_num_err}. We conclude that as $n$ is increased, one also needs to increase $p$ for a stable procedure and consistent description. 
We will discuss this issue in more detail in \cref{app:convergence}.

\begin{table}[h]
\centering
\begin{tabular}{|c|cc|cc|cc|}
    \hline
    & \multicolumn{2}{c|}{$p=1$} & \multicolumn{2}{c|}{$p=5$} & \multicolumn{2}{c|}{$p=9$} \\
    \hline
    $n$ & $\epsilon_{\text{bare}}$ & $\epsilon_{\text{smooth}}$ & $\epsilon_{\text{bare}}$ & $\epsilon_{\text{smooth}}$ & $\epsilon_{\text{bare}}$ & $\epsilon_{\text{smooth}}$ \\
    \hline
    $1$ & 0.00057 & 0.00057 & 0.00100 & 0.00008 & 0.00117 & 0.00926 \\
    $2$ & 0.19709 & 0.00057 & 0.00248 & 0.00002 & 0.00026 & 0.00019 \\
    $3$ & 0.41866 & 0.00046 & 0.10895 & 0.00096 & 0.03595 & 0.00033 \\
    \hline
\end{tabular}
\caption{Deviation of the self-energy from the area law in $D=2$. The value $\epsilon_{\text{bare}}$ corresponds to the deviation of the bare data and $\epsilon_{\text{smooth}}$ to the deviation of the smoothed self-energy.}
\label{tab:area_law_D=2}
\end{table}

\begin{table}[h]
\centering
\begin{tabular}{|c|cc|cc|}
    \hline
    & \multicolumn{2}{c|}{$p=1$} & \multicolumn{2}{c|}{$p=7$} \\
    \hline
    $n$ & $\epsilon_{\text{bare}}$ & $\epsilon_{\text{smooth}}$ & $\epsilon_{\text{bare}}$ & $\epsilon_{\text{smooth}}$ \\
    \hline
    $1$ & 0.00041 & 0.00041 & 0.00014 & 0.00692 \\
    $2$ & 0.11739 & 0.00109 & 0.00075 & 0.00004 \\
    $3$ & 0.23520 & 0.00202 & 0.07588 & 0.00086 \\
    \hline
\end{tabular}
\caption{Same as \cref{tab:area_law_D=2}, but in $D=3$.}
\label{tab:area_law_D=3}
\end{table}

We come back to the smoothing procedure. The parabola in \cref{eqn:parabolic} should be adjusted such that the sum rule is fulfilled, which is one condition for the extrapolation parameters. 
Two more conditions result from imposing that the 0th and 1st derivatives of $\imagpart \Sigma(\omega)$ are continuous
at the connection point $\omega_{\conn}$. 

We note that one could also derive a sum rule for the second moment of the self-energy and use it an alternative condition instead of imposing continuity of the first derivative. We tested this and found that in those cases, where the bare data fulfill the sum rule pretty well replacing the conditions makes only a minor difference, i.e., using the second-moment condition gives a result that is approximately cusp-free. When the bare data strongly violate the sum rule, the sum rule for the second moment is violated even more
so that it is of no use. Hence, we refrain from using this alternative.

In practice, there can be several solutions to the set of conditions. The following strategy to determine the presumably best suited one is employed. First, we search for local minima in the functional of the extrapolated self-energy
\begin{align}
    \Phi[\omega_{\text{conn}}] &\coloneqq \frac1{A} \left| A - \int_{-\infty}^{\infty} \imagpart \Sigma^{(n)}(\omega)[\omega_{\text{conn}}] \mathrm{d} \omega \right|,
\end{align}
as a function of $\omega_{\text{conn}}$ for which $\Phi[\omega_{\text{conn}}]<\epsilon$ with $\epsilon=\epsilon_{\min}=\num{1e-3}$, i.e., for which the sum rule is approximately fulfilled. We select the minimum with the smallest $|\omega_{\text{conn}}|$
that is not within the artifact at $\omega\approx 0$ itself. Solutions within $|\omega|< |\omega_{\text{conn,min}}|\eqqcolon 0.5 J$ do not fully remove the artifact and are thus ignored. If no valid minimum is found, the threshold  $\epsilon$ is successively increased
in steps of $\epsilon_{\min}$ until at least one valid minimum is found. 

\begin{figure*}[ht]
    \centering
    \includegraphics[width=\textwidth]{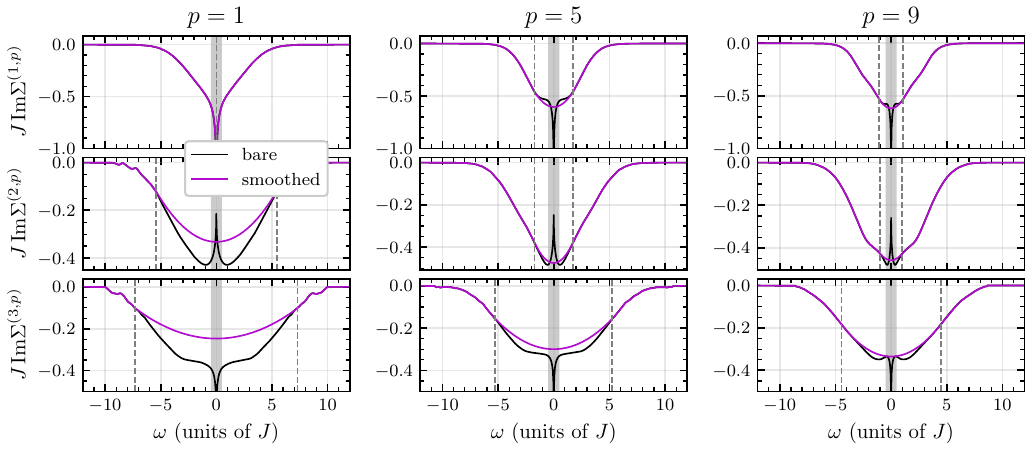}
    \caption{Smoothing of the cusp/notch in the self-energy in $D=2$. The input cluster size $p$ increases with the column and the termination order $n$ with the row. The applied extrapolation is parabolic according to \cref{eqn:parabolic} in all cases. The fit parameters were determined imposing the sum rule and continuity of the 0th and 1st derivative, see main text. The shaded region indicates the area $|\omega| <|\omega_{\text{conn},\min}|$, which is avoided in the search for $\omega_{\conn}$. The resulting 
    $\omega_{\conn}$ is indicated by the vertical dashed black lines. Note that for $p=1, n=1$, no valid fit is found so that the black and purple line are identical.}
    \label{fig:Sigma_smooth_D=2}
\end{figure*}

\begin{figure*}[ht]
    \centering
    \includegraphics[width=0.66\textwidth]{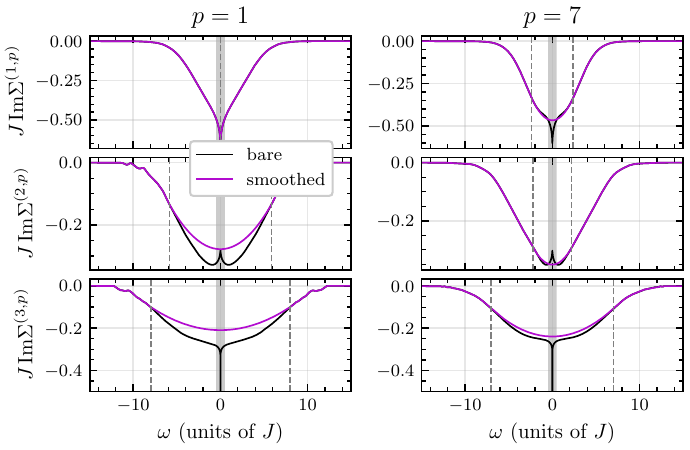}
    \caption{Same as \cref{fig:Sigma_smooth_D=2}, but in $D=3$.}
    \label{fig:Sigma_smooth_D=3}
\end{figure*}

The self-energies extrapolated according to this procedure are shown in \cref{fig:Sigma_smooth_D=2} and \cref{fig:Sigma_smooth_D=3} for $D=2$ and $D=3$, respectively. The deviations of the sum rule after smoothing are shown in \cref{tab:area_law_D=2} and \cref{tab:area_law_D=3}. Particularly for $p=1$, $n=1$, the extrapolation is not successful because the curvature of the self-energy does not allow for a parabolic fit with continuous 0th and 1st derivatives. For all other orders, a valid extrapolation is found
with $\epsilon_{\text{smooth}}<\num{1e-2}$. One can clearly see that the net impact of the extrapolation decreases with increasing $p$ and $n$. This agrees  with the behavior of $\epsilon_{\text{bare}}$,
which also decreases for increasing $p$ and $n$. For $p=1$ and $n>1$, the extrapolation scheme cuts off a large part of the numerical self-energy, which is not plausible. However, we do not attribute this problem to the extrapolation strategy, but rather conclude that the input propagator from single-site spinDMFT is too inaccurate to justify the use of higher orders than $n=1$. Examples for the success of the extrapolation strategy can be seen for $n=2$ and the highest cluster size $p$. 
Here the extrapolation affects only the unphysical part of the self-energy close to $\omega=0$.

\section{Observation of convergence}
\label{app:convergence}

In this appendix, we qualitatively analyze the convergence of the method with respect to order $n$ and cluster size $p$. We consider the Heisenberg model with nearest-neighbor interactions. The main focus lies on the convergence of the self-energy and we deduce a strategy to 
to determine optimal choices for the order $n$.

\begin{figure*}[ht]
    \centering    \includegraphics[width=\linewidth]{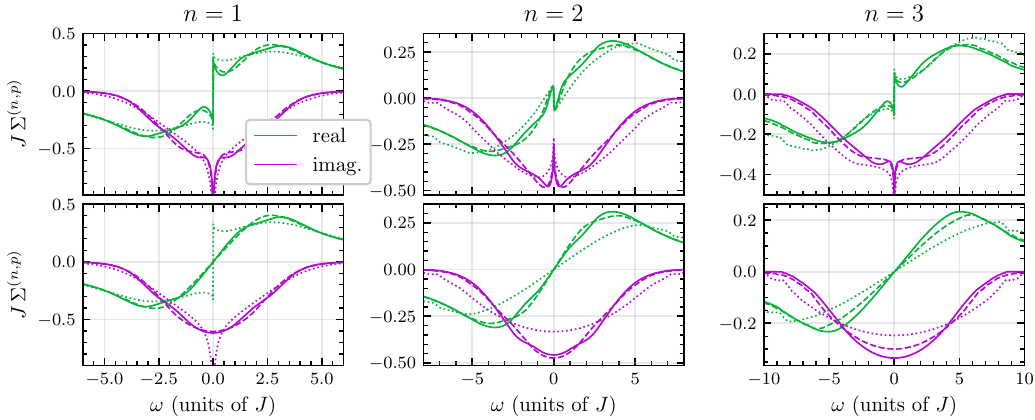}
    \caption{Convergence of the self-energy with respect to the cluster size $p$ considering $D=2$ and different orders $n$. 
    The bare (top) and extrapolated (bottom) self-energies are displayed for increasing $n$ from left to right. The results for the three cluster sizes $p=1,5,9$ are shown by dotted, dashed and solid lines, respectively.}
    \label{fig:Sigma_inputconv}
\end{figure*}

In \cref{fig:Sigma_inputconv}, we analyze the convergence with respect to the cluster size $p$ used for the computation
of the input autocorrelation for different orders $n$. We focus on $D=2$ because in $D=3$, only two different cluster sizes, $p=1$ and $p=7$ are available preventing meaningful statements about the convergence.
The next larger cluster shell would contain $p=19$ spins, which is too demanding computationally. 
In $D=2$, we access three different cluster sizes, $p=1$, $p=5$ (nearest neighbors) and $p=9$ (nearest and next-nearest neighbors). The upper panels show the bare and the lower panels the extrapolated self-energies. The overall shape of the single-site and the cluster calculations is the same for fixed $n$, but the quantitative  difference is considerable for $n>1$. However, considering $n=2$, the difference between $p=5$ and $p=9$ turns out to be much smaller, i.e., the effect of the next-nearest neighbors is by far smaller than that of the nearest neighbors. This qualitatively points towards numerical convergence for $p\to \infty$. 

For $n=3$, even the results for $p=5$ and $p=9$ deviate notably from each other. This is in accordance to what was discussed above. The higher the order $n$, the more the self-energy is prone to inaccuracies of the input propagator. 
At the same time, $n$ should be chosen to be as large as possible to include more exact geometrical information
on the spin system. This implies the existence of a sweet spot between small and large $n$, which lies at $n=2$ in 2D
according to \cref{fig:Sigma_inputconv}. We assume that this order is also the optimal choice in the 3D system.

\begin{figure*}[ht]
    \centering
    \includegraphics[width=\textwidth]{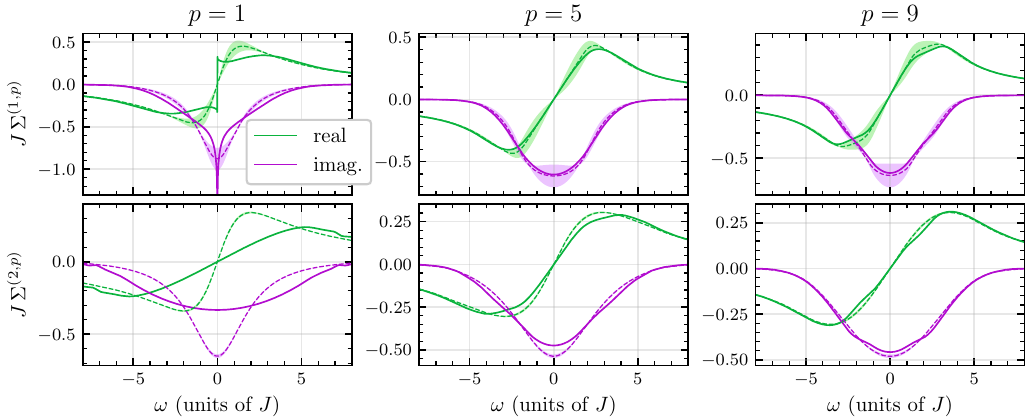}
    \caption{Convergence of the self-energy with respect to the order $n$ in $D=2$ for different cluster sizes $p$, 
    shown in different columns. In each row, the self-energy $\Sigma^{(n,p)}$ (solid line) is compared to the effective one 
    $\tilde{\Sigma}^{(n,p)}_{\vck}$ determined from the next higher order (dashed line) 
    as defined in \cref{eqn:Sigma_effective}. The remaining $\vck$-dependence is indicated as standard deviation 
    by the shaded area around the corresponding line.}
    \label{fig:Sigma_truncconv_D=2}
\end{figure*}

\begin{figure*}[ht]
    \centering
    \includegraphics[width=0.66\textwidth]{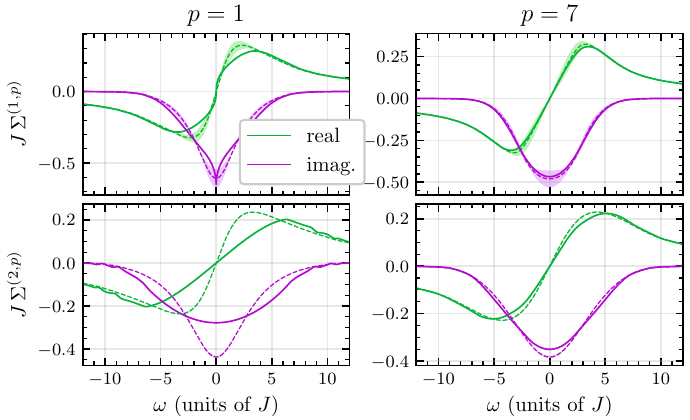}
    \caption{Same as \cref{fig:Sigma_truncconv_D=2}, but for $D=3$.}
    \label{fig:Sigma_truncconv_D=3}
\end{figure*}

Next, we turn to the convergence with respect to the order $n$. We first note that the self-energies for different $n$ cannot be compared directly because they represent different physical objects. Two self-energies of subsequent orders are related via the recursion formula \cref{eqn:recursion_sigma_b}. Therefore, in order to track the actual convergence between two orders $n$ and $n+1$, one has to compare $\Sigma^{(n)}$ to 
\begin{align}
    \tilde{\Sigma}^{(n)}_{\vck}(\omega)  &\coloneqq \frac1{\omega-\Sigma^{(n+1)}(\omega) R^{(n+1)}_{\vck}}.
    \label{eqn:Sigma_effective}
\end{align}
The results are depicted for $n=1,2$ in \cref{fig:Sigma_truncconv_D=2} for $D=2$ and in \cref{fig:Sigma_truncconv_D=3} for $D=3$. 
The shaded areas indicate the standard deviation 
of $\tilde{\Sigma}^{(n)}_{\vck}$ due to its remaining momentum dependence in the Brillouin zone. 
This momentum dependence limits the possibility for a convergence in the  strict mathematical  sense. 
But the standard deviation is only discernible in the first resolvent 
around $\omega=0$. For the higher orders, the agreement between $\Sigma^{(n)}$ and $\tilde{\Sigma}^{(n)}_{\vck}$ is excellent, which indicates fast convergence with respect to $n$. The unimportance of the momentum dependence can be traced back to the 
rapid decrease of the momentum
dependence of the self-energies upon increasing the dimension or the order $n$, see \cref{fig:contfrac_coeff_ratios}. 

Yet, considerable deviations are obtained for $n=2$, $p=1$, and moderate deviations for the cluster calculations that include only the nearest neighbors, i.e., $p=5$ in $D=2$ and $p=7$ in $D=3$. These observations are again attributed to the increasing instability of the procedure if $n$ is increased too much. A good convergence from small to large $n$ appears only if $p$ is large enough: For $D=2$, $p=9$, the difference between order $n=2$ and the effective order for $n=3$ is very small.

\section{Connection between analyticity  of the self-energy and spin diffusion}
\label{app:smoothness_and_diffusion}

To exhibit spin diffusion, the imaginary part of the resolvent needs to be of the form  \cite{Forster75}
\begin{align}
    \imagpart f_{\vck}(\omega) &= -\frac{N^{(0)}\mathcal{D} k^2}{\omega^2 + \mathcal{D}^2 k^4}.
    \label{eqn:necessary_for_diffusion}
\end{align}
in the low-$\omega$ and low-$k$ regime at high temperature. Here $\omega$ and $k$ are assumed to be of the
same order; none is negligible relative to the other.

The behavior \eqref{eqn:necessary_for_diffusion} is indeed obtained in the Mori-Zwanzig approach if we require 
the self-energy to be analytic at $\omega=0$. 
To derive this behavior, we consider the  continued fraction terminated by the local self-energy.
It is denoted in the following way
\begin{align}
    f_{\vck}^{(n)}(\omega) &= \frac{N^{(0)}}{\omega -} \frac{R^{(1)}_{\vck}}{\omega -}\frac{R^{(2)}_{\vck}}{\omega -}\dots \frac{R^{(n-1)}_{\vck}}{\omega -} R^{(n)}_{\vck} \Sigma^{(n)}(\omega).
\end{align}
For small values of $k$, we have 
\begin{align}
    R_{\vck}^{(1)} &\approx k^2 \frac{c_1a^2J^2}{N^{(0)}}, & R_{\vck}^{(l)}&\approx \frac{c_l J^2}{c_{l-1}}, & l&> 1. 
\end{align}
Analyticity of the self-energy for small $\omega$ entails
\begin{align}
   \Sigma^{(n)}(\omega) &\approx \im \Sigma_0 +{\cal O}(\omega)
\end{align}
with $\Sigma_0$ being some real-valued negative constant. As we are interested in the low-$\omega$ regime,
we omit terms ${\cal O}(\omega)$ relative to any constant so that 
\begin{align}
    f_{\vck}^{(n)}(\omega) &= \frac{N^{(0)}}{\omega-} \frac{k^2 \frac{c_1a^2J^2}{N^{(0)}}}{0-}\frac{\frac{c_2 J^2}{c_{1}}}{0-}\dots \frac{\frac{c_{n-1} J^2}{c_{n-2}}}{0-} \frac{c_{n} J^2}{c_{n-1}} \im\Sigma_0.
\end{align}
Note that we cannot ignore $\omega$ in the first fraction because the second term is proportional to $k$ 
which is considered to be of equal magnitude. Simplifying this expression, we arrive at 
\begin{subequations}
\begin{align}
    f_{\vck}^{(n)}(\omega) &= \frac{N^{(0)}}{\omega-\frac{\im k^2 a^2 J}{N^{0}} f_{\mathrm{R}}^{(n)}}, \\
    f_{\mathrm{R}}^{(n)} &\coloneqq \left( c_n \Sigma_0 J \right)^{(-1)^{n+1}} \prod_{l=1}^{n-1} \left( c_l \right)^{2(-1)^{l+1}}
\end{align}
and, finally, at
\begin{align}
\label{eq:diffus-result}
    \imagpart f_{\vck}^{(n)}(\omega) &= 
    \frac{N^{(0)} \frac{a^2 J}{N^{(0)}} f_{\mathrm{R}}^{(n)} k^2}{\omega^2 + \left(\frac{a^2 J}{N^{0}} f_{\mathrm{R}}^{(n)}\right)^2 k^4},
\end{align}
\end{subequations}
which is of the same form as \cref{eqn:necessary_for_diffusion}. 
This derivation proves that analyticity of the self-energy is a sufficient condition for spin diffusion. 
Comparing \cref{eqn:necessary_for_diffusion} with \cref{eq:diffus-result} one identifies
\begin{align}
    \frac{\mathcal{D}^{(n)}}{a^2 J} &= -\frac{f_{\mathrm{R}}^{(n)}}{N^{(0)}}.
\end{align}

To compute the autocorrelation from the resolvent, we also need the real part in the low-$\vck$, low-$\omega$ regime to be
\begin{align}
    \realpart f_{\vck}^{(n)}(\omega) &= \frac{N^{(0)}\omega}{\omega^2 + \mathcal{D}^2 k^4}.
\end{align}
This can be derived from the Kramers-Kronig relation and the residue theorem. Then, we deduce 
\begin{subequations}
\begin{align}
    g_{\vck}(t) &\propto\int_{-\infty}^{\infty} \mathrm{d}\omega \, \left(\imagpart f_{\vck}(\omega) -\im \realpart f_{\vck}(\omega) \right) \, \mathrm{e}^{-\im \omega t} \\
    &\propto (1-\frac1{\mathcal{D}k^2}\partial_t) \mathrm{e}^{-\mathcal{D}k^2 |t|} \propto \Theta(t) \, \mathrm{e}^{-\mathcal{D}k^2 |t|}
\end{align}
\end{subequations}
and, therefore,
\begin{align}
    g_{ii}(t) &\propto  \int_{\mathrm{BZ}} \mathrm{d}^D k \, g_{\vck}(t) \propto \Theta(t) |t|^{\frac{D}{2}}
\end{align}
for large times $t$. This directly shows how the analyticity of the self-energy yields the power law tails 
in the temporal behavior of the spin autocorrelations as displayed in \cref{fig:autocorr_upd}.

%%%

\section{Spin diffusion in different  orders}
\label{app:diffusion_termination_orders}

First, we provide the coefficients required for computing the diffusion constants. For the Heisenberg model, they are defined in \cref{eqn:coeffs_c} and provided in \cref{tab:Heisenberg_diffconst_coeff}. 

\begin{table}[ht]
    \centering
    \begin{tabular}{|c|cc|}
    \hline
    & $D=2$ & $D=3$ \\
    \hline
    $n=1$ & 0.1250 & 0.1250\\
    $n=2$ & 0.3125 & 0.5625\\
    $n=3$ & 1.9531 & 6.0469\\
    \hline
    \end{tabular}
    \caption{Coefficients $c_n$ as defined in \cref{eqn:coeffs_c} for the second-order momentum contribution ($\propto k^2$) to $N^{(n)}_{\vck}$ in the Heisenberg model. The values for the coefficients $c_1$ and $c_2$ are exact; the other values are exact to the given accuracy.}
    \label{tab:Heisenberg_diffconst_coeff}
\end{table}

For the  dipolar model, the coefficients are defined in \cref{eqn:coeffs_c_dipolar} and provided in \cref{tab:dipolar_diffconst_coeff} 
for the indicated magnetic-field direction with respect to the crystal axes. We remind the reader that $1/R$-extrapolation is needed for the estimation.

\begin{table}[ht]
    \begin{tabular}{|l|ccc|}
    \hline
    & $[100]$ & $[110]$ & $[111]$ \\
    \hline
    $n=1$ & $0.18$ & $0.086$ & $0.07$ \\
    $n=2$ & $1.4$ & $0.34$ & $0.12$ \\
    \hline
    \end{tabular}
    \caption{Coefficients as defined in \cref{eqn:coeffs_c} for the second-order momentum contribution ($\propto k^2$) to $N^{(n)}_{\vck}$ considering the dipolar model for CaF$_2$ and different field directions $[hkl]$ with respect to the crystal axis system. The estimated errors due to the extrapolation are below $\num{1e-2}$.}
    \label{tab:dipolar_diffconst_coeff}
\end{table}

\begin{widetext}
The equations needed to extract the dynamic conductivity at zero momentum read
\begin{subequations}
\begin{align}
    \frac{\sigma_{\vck=\vec{0}}^{(n)} (\omega)}{\chi J a^2} &= -\frac{c_{n}}{N^{(0)}}  \imagpart \Sigma^{(n)}(\omega) \prod_{l=1}^{n-1} f_l^{(n)} (\omega) 
    \\
    f_l^{(n)}(\omega) &\coloneqq \Biggl[
    \Big(\omega \big[ 1+ \sum_{m=1}^{l-1} \frac{(-1)^m c_m}{c_{n-l}} \prod_{p=l-m}^{l-1} f_p(\omega)\big] 
    + \frac{(-1)^{l} c_n}{c_{n-l}}J\, \realpart \Sigma^{(n)}(\omega) \prod_{p=1}^{l-1} f_p(\omega) \Big)^2 
    \nonumber
    \\
    & \qquad + \Big(\frac{c_n}{c_{n-l}} J \,\imagpart \Sigma^{(n)}(\omega) \prod_{p=1}^{l-1} f_p(\omega)\Big)^2  \Biggr]^{-1}
\end{align}
\end{subequations}
The resulting final equation for the diffusion constant is given by
\begin{align}
    \frac{\mathcal{D}^{(n)}}{J a^2} &= \lim_{\omega\to 0}\frac{\sigma_{\vck=\vec{0}}^{(n)} (\omega)}{\chi J a^2} = \frac{\left(-c_n J \,\imagpart \Sigma^{(n)}(0)\right)^{(-1)^{n+1}} }{N^{(0)}} \prod_{l=1}^{n-1} c_l^{2(-1)^{l+1}}.
\end{align}
\end{widetext}

\bibliography{literature.bib}

\end{document}